\documentclass{article}
\usepackage{ijcai27}
\usepackage{times}
\usepackage[hyphens]{url}
\usepackage{graphicx}
\usepackage[small]{caption}
\usepackage{booktabs}
\usepackage{tabularx}
\usepackage{array}
\usepackage{amsmath,amssymb,amsthm}

\newtheorem{theorem}{Theorem}
\newtheorem{lemma}{Lemma}
\newtheorem{proposition}{Proposition}
\newtheorem{corollary}{Corollary}
\theoremstyle{definition}
\newtheorem{definition}{Definition}
\theoremstyle{remark}

\newcommand{\R}{\mathbb{R}}
\newcommand{\Z}{\mathbb{Z}}
\newcommand{\Nset}{\mathbb{N}}
\newcommand{\calA}{\mathcal{A}}
\newcommand{\calV}{\mathcal{V}}
\newcommand{\Vmon}{\mathcal{V}_{\mathrm{mon}}}
\newcommand{\Vsub}{\mathcal{V}_{\mathrm{sub}}}
\newcommand{\Vcov}{\mathcal{V}_{\mathrm{cov}}}
\newcommand{\Vadd}{\mathcal{V}_{\mathrm{add}}^{>0}}
\newcommand{\EFXzero}{\mathrm{EFX}_0}

\newcommand{\GMMS}{\mathrm{GMMS}}
\newcommand{\EPMMS}{\mathrm{EPMMS}}

\title{Sharp Nonexistence Threshold and Constant-Surplus Lifting for Pairwise Maximin Share}
\newcommand{\PaperPdfAuthor}{Haoyu Wu, Zhe Hou, Jin Song Dong}
\author{
Haoyu Wu$^1$\footnote{Corresponding author.}\and
Zhe Hou$^2$\And
Jin Song Dong$^{1}$\\
\affiliations
$^1$National University of Singapore\\
$^2$Griffith University\\
}
\date{}

\begin{document}
\maketitle

\begin{abstract}
Pairwise maximin share (PMMS) requires each agent to value her bundle at least as much as the best value she can guarantee on the less valuable side of a bipartition of her bundle with any rival's. For normalised monotone, submodular and weighted-coverage valuations ($n\ge2$) the exact threshold is $m^\star(n)=n+2$: singleton drafting gives PMMS for $m\le n+1$, whereas balanced pair cuts break it for strictly monotone coverage at every $m\ge n+2$, separating coverage from additivity. Positive powers drop the normalised monotone infimum from $1$ to $0$ at $m=n+2$, attained by a weakly monotone profile at $n=2, m\ge4$ yet unattained even weakly at $n\ge3, m=n+2$. For strictly positive additive valuations ($n\ge3$), cloning yields $m^\star_{\Vadd}(n)\le n+6$, while a full-rank family with distinct strict rankings keeps a uniform barrier below $1$ for all $n\ge3, m\ge n+6$. Our cut guard $c_0^{(n_0)}\le\theta$ lifts any positive additive $(n_0,m_0)$ base ($n_0\ge2, m_0\ge n_0+1$) to all $n\ge n_0$ at fixed surplus, covering surplus-$6$ and Feldman and Nissan's surplus-$19$ bases.
\end{abstract}

\section{Introduction}
\label{sec:intro}

Indivisible fair division allocates $m$ goods among $n$ agents under discrete relaxations of exact fairness: envy-freeness up to one good (EF1)~\cite{LiptonEtAl2004,Budish2011}, maximin share (MMS)~\cite{Budish2011}, envy-freeness up to any good (EFX), and pairwise maximin share (PMMS)~\cite{CaragiannisEtAl2019}. PMMS lifts cut-and-choose to each ordered pair $(i,j)$, requiring $v_i(A_i)\ge\mu_i^2(A_i \cup A_j)$; under strictly positive additive valuations it implies EFX~\cite{CaragiannisEtAl2019}.

The surplus $m-n$ governs exact pairwise fairness. For $m\le n+1$, sequential singleton drafting confines every pair pool to three goods, so each bipartition has a singleton or empty side that cannot beat the drafter's choice. At $m=n+2$ balanced two-versus-two cuts arise, governed by pair overlaps. Pinpointing this minimal obstruction size exposes the mechanism and separates weighted coverage from additivity, which still guarantees groupwise maximin share (GMMS) and hence PMMS at $m=n+2$~\cite[preprint Cor.~5.4]{AmanatidisMarkakisNtokos2020}. Finite counterexamples need not persist as $n$ grows at fixed surplus. We address three questions: when exact pairwise fairness first fails, how the boundary depends on the valuation class, and how obstructions transfer to larger markets at fixed surplus.

\begin{table*}[t]
\centering
\small
\setlength{\tabcolsep}{2.5pt}
\begin{tabularx}{\textwidth}{@{}lcl>{\raggedright\arraybackslash}X>{\raggedright\arraybackslash}p{.235\textwidth}@{}}
\toprule
Valuations & Agents & Goods & PMMS result & Source \\
\midrule
Monotone & $n\ge1$ & $m\le n+1$ & Universal existence & Thm.~\ref{thm:monotone-exists} \\
Monotone & $n\ge2$ & $n+O(\log n)$, $n+5$ & Prior and derived obstructions & \cite[Prop.~3.1]{ByrkaMalinkaPonitka2026}, App.~\ref{app:implicit-c5} \\
Cov./submod./mon. & $n\ge2$ & $m\ge n+2$ & Failure, sharp at $m=n+2$; witness has MMS ($n\ge3$) and $\EFXzero$ at equality. & Thm.~\ref{thm:coverage-sharp}, Props.~\ref{prop:mms-coexistence}--\ref{prop:coverage-padding}, \cite{Mahara2024} \\
Monotone & $n\ge2$ & $m\ge n+2$ & Infimum $0$, attained for $n=2$. Unattained under strict monotonicity and at equality for $n\ge3$. & Thm.~\ref{thm:monotone-power}, Prop.~\ref{prop:zero-attainment} \\
Additive & $n\ge2$ & $m\le n+2$ & GMMS (hence PMMS); at $n=2$, PMMS for all $m$ by cut-and-choose & \cite[preprint Cor.~5.4]{AmanatidisMarkakisNtokos2020} \\
Additive & $3$ & $9$ & Prior exact obstructions & \cite{Golz2026,BeiEtAl2026} \\
Positive additive & $n\ge3$ & $m\ge n+6$ & Exact obstructions. At equality, $[1,92]$ weights and MMS for $n\ge4$. & Cor.~\ref{cor:additive-linear}, \cite[Thm.~2]{Hummel2023} \\
Positive additive & $n\ge3$ & $m\ge n+6$ & Distinct strict rankings, row rank $n$; $\rho\le490/491$ at $m=n+6$ and $\rho<491/492$ for all $m\ge n+6$ & Thm.~\ref{thm:strict-rankings} \\
Additive & Any & Any & Universal factor $(\sqrt{17}-1)/4\approx0.7808$ & \cite[Thm.~6.6.2]{Kurokawa2017} \\
Positive additive & $n\ge3$ & $m\ge n+6$ & Individual witness optima $78/79$, $q_{\mathrm L}$, $q_{\mathrm{Malek}}$ at $m=n+6$; infimum bounds for $m>n+6$. & Cor.~\ref{cor:approx-instantiations}, App.~\ref{app:lift-instantiations} \\
Additive & $6$ & $25$ & Optimum $q_{\mathrm{FN}}=(\sqrt{79}-5)/4$. Unrestricted upper bound. & \cite[Thm.~5.2]{FeldmanNissan2026} \\
Real / integer additive & $n\ge6$ & $m\ge n+19$ & Real witness $\le c_6=(4\sqrt{79}-17)/19$ at $m=n+19$; integer infimum $\le c_6$ for $m\ge n+19$. & Cor.~\ref{cor:approx-instantiations}, App.~\ref{app:lift-instantiations} \\
\bottomrule
\end{tabularx}
\caption{Existence thresholds and approximation bounds for pairwise maximin share fairness.}
\label{tab:pmms-landscape}
\end{table*}

\subsection{Main Contributions}
\label{sec:contributions}

Table~\ref{tab:pmms-landscape} summarises the barriers established below; the contributions are prioritised as follows.
\begin{enumerate}
    \item \textbf{Exact monotone and coverage threshold (\S\ref{sec:monotone}).} For $n\ge2$ we prove $m^\star(n)=n+2$ for $\Vmon,\Vsub,\Vcov$: monotone PMMS holds for $m\le n+1$, whereas strictly monotone weighted coverage fails PMMS for every $m\ge n+2$, despite admitting global MMS ($n\ge3$) and $\EFXzero$ ($m=n+2$), separating coverage from additivity.
    \item \textbf{Monotone collapse and attainment (\S\ref{sec:monotone-approx}).} Positive powers drop the normalised monotone and strictly monotone infima from $1$ ($m\le n+1$) to $0$ ($m\ge n+2$), whereas convex powers ($p>1$) break submodularity and coverage on our witnesses; zero is never attained strictly for $m\ge n$, is attained by a weakly monotone profile at $n=2,m\ge4$, and is unattained even weakly at $n\ge3,m=n+2$.
    \item \textbf{Constant-surplus additive lifting and robustness (\S\ref{sec:additive}--\S\ref{sec:approx}).} Arbitrary-base cloning gives $m^\star_{\Vadd}(n)\le n+6$ for $n\ge3$ ($[1,92]$ weights; MMS at equality for $n\ge4$), and the cut guard $c_0^{(n_0)}\le\theta$ lifts finite barriers to all $n\ge n_0$ at fixed surplus $m_0-n_0$, covering surplus-$6$ bases and Feldman--Nissan's $(6,25)$ base at surplus~$19$; an explicit full-rank family with distinct strict rankings attains weight $O(m+r^2)$ ($\Theta(m)$ at $r=0$) and uniform barrier $\le 490/491$ ($r=0$), $<491/492$ ($r\ge0$).
\end{enumerate}
Sections~\ref{sec:monotone}--\ref{sec:approx} adapt the isolation paradigm of \citeauthor{AkramiEtAl2026}~\shortcite[Lemma~3.5]{AkramiEtAl2026} via strict monotonicity (Theorem~\ref{thm:coverage-sharp}), positive $\EFXzero$ splits (Theorem~\ref{thm:additive-clone}) and the cut guard (Theorem~\ref{thm:approx-clone}).

\subsection{Related Work}
\label{sec:related-work}

\paragraph{Existence and minimal obstruction size.} Exact PMMS holds for identical monotone valuations via leximin and GMMS~\cite[Thm.~3]{BarmanEtAl2018}, for additive valuations with $m\le n+2$~\cite[preprint Thm.~5.1, Cor.~5.4]{AmanatidisMarkakisNtokos2020}, for binary MMS-feasible and additive top-two domains~\cite[AAAI Thm.~3; arXiv:2507.14957v2, Thm.~4]{ByrkaMalinkaPonitka2026}, for factored bi-valued goods~\cite[Thm.~4.2]{LinWuZhou2026}, and for additive multigraph orientations~\cite[Thm.~1]{ChristodoulouMastrakoulis2026}. Global additive MMS extends to $n+3$~\cite{BouveretLemaitre2016}, $n+5$~\cite{FeigeSapirTauber2021} and $n+6$ ($n\ne3$)~\cite[Thm.~2]{Hummel2023}, whereas monotone MMS has asymptotic minimum obstruction size $n+\Theta(\log n)$~\cite[Thm.~1]{Feige2026FewItems}. For PMMS obstructions, \citeauthor{ByrkaMalinkaPonitka2026}~\shortcite[Prop.~3.1]{ByrkaMalinkaPonitka2026} give $n+O(\log n)$ monotone instances and ask whether $n+O(1)$ suffices (Open Problem~2); perturbing coverage EFX obstructions~\cite{AkramiEtAl2026} and padding at $n=2$ implicitly gives $C=5$ (Appendix~\ref{app:implicit-c5}). Additive obstructions occur at $(4,52)$~\cite{Aziz2026} and $(3,9)$~\cite{Golz2026,BeiEtAl2026,Malek2026}; combining \citeauthor{HeTao2026}~\shortcite[Remark~1]{HeTao2026} with \citeauthor{BeiEtAl2026}~\shortcite[Lemma~1]{BeiEtAl2026} yields $n(n+4\lceil n/2\rceil+1)$ goods ($n\ge4$), and deciding additive PMMS existence is NP-hard~\cite[Thm.~5]{BeiEtAl2026}.

\paragraph{Valuation classes and fairness separations.} Matroid-rank valuations admit partial PMMS~\cite[Thm.~4.1]{BarmanVerma2021}, and for additive valuations PMMS implies tight $10/17$-MMS~\cite[Cor.~4.3]{Qin2026}, yet exact additive MMS may fail~\cite{KurokawaProcacciaWang2018}; implication studies and a hierarchy of twenty-two notions map these relations~\cite{AmanatidisBirmpasMarkakis2018,AmanatidisEtAl2023,GargSharma2026}. The two-agent binary monotone $(2,4)$ nonexistence~\cite{BabichenkoEtAl2024,GhodsiEtAl2022} is a four-good clash; our coverage family realises it strictly within monotone weighted coverage for every $n\ge2$ at $m=n+2$, separating coverage from additivity alongside global MMS ($n\ge3$) and $\EFXzero$.

\paragraph{Approximation barriers and instance lifting.} For unrestricted additive valuations, maximum Nash welfare (MNW) gives $\approx 0.618$-PMMS~\cite{CaragiannisEtAl2019}, while \citeauthor{Kurokawa2017}~\shortcite[Thm.~6.6.2]{Kurokawa2017} obtains polynomial-time $(\sqrt{17}-1)/4\approx 0.7808$-PMMS, the best unrestricted lower bound in our review. Stronger positive bounds hold for bounded valuation range~\cite[Thm.~4.2]{BarmanKarPathak2024}, fractionally subadditive (XOS) and subadditive multigraph orientations~\cite[Thm.~8; arXiv:2506.20317v2, Lemma~9]{ChristodoulouMastrakoulis2026}, bi-valued MNW~\cite[Thms.~4.5 and~4.7]{LinWuZhou2026}, additive GMMS~\cite{AmanatidisEtAl2026}, and ordered PMMS or epistemic pairwise maximin share (EPMMS)~\cite{FeldmanEtAl2026,FeldmanNissan2026,Wang2026PolynomialEPMMS}. Finite additive upper bounds have progressed from $(3,9)$ witnesses, including a distinct-strict profile at $87151/88293$~\cite[Table~2]{Wang2026PolynomialEPMMS}, and $(3,12)$--$(3,15)$ common strict obstructions~\cite{FeldmanNissan2026,Wang2026PolynomialEPMMS}, to the unrestricted $(6,25)$ bound $q_{\mathrm{FN}}=(\sqrt{79}-5)/4$~\cite[Thm.~5.2]{FeldmanNissan2026}. Our lifting framework asks whether such barriers persist as $n$ grows at fixed surplus.

\section{Preliminaries}
\label{sec:prelim}

Write $[d] := \{0, \dots, d-1\}$. An instance has $n \ge 1$ agents $N = [n]$, $m \ge 0$ goods $M = [m]$, and valuations $v_i : 2^M \to \R_{\ge 0}$. A valuation $v_i$ is \emph{normalised} if $v_i(\emptyset) = 0$, \emph{monotone} if $S \subseteq T \Rightarrow v_i(S) \le v_i(T)$, \emph{strictly monotone} if $S \subsetneq T \Rightarrow v_i(S) < v_i(T)$, \emph{submodular} if $v_i(S \cup T) + v_i(S \cap T) \le v_i(S) + v_i(T)$, \emph{weighted-coverage} if $v_i(S) = \sum_{e \in \bigcup_{g \in S} F_g} \lambda_{i,e}$ (finite universe $U$, $F_g \subseteq U$, $\lambda_{i,e} \ge 0$), \emph{additive} if $v_i(S) = \sum_{g \in S} w_{i,g}$ ($w_{i,g} \ge 0$), and \emph{strictly positive additive} if $w_{i,g} > 0$. Let $\Vmon$, $\Vsub$, $\Vcov$, $\Vadd$ denote the normalised monotone, normalised monotone submodular, weighted-coverage, and strictly positive additive classes ($\Vadd \subsetneq \Vcov \subsetneq \Vsub \subsetneq \Vmon$ for $m \ge 3$; at $m = 2$, $\Vcov = \Vsub$); $v_i$ is \emph{strictly nonadditive} if $v_i(S \cup T) < v_i(S) + v_i(T)$ for some disjoint $S, T$.

An \emph{allocation} is a complete labelled partition $\calA = (A_0, \dots, A_{n-1})$ of $M$ (empty parts allowed). Let $\Pi_d(S)$ be the ordered $d$-partitions of $S$ (empty parts allowed), and define agent~$i$'s $d$-way maximin share $\mu_i^d(S) := \max_{(T_0,\dots,T_{d-1}) \in \Pi_d(S)} \min_r v_i(T_r)$, so $\mu_i^2(S) = \max_{T \subseteq S} \min\{v_i(T), v_i(S \setminus T)\}$ and $\mu_i^n(M)$ is global MMS.

\begin{definition}[Fairness notions]
\label{def:fairness}
For $\alpha \in [0, 1]$, a complete allocation $\calA$ is: (i)~\emph{$\alpha$-PMMS} if $v_i(A_i) \ge \alpha \, \mu_i^2(A_i \cup A_j)$ for all ordered $i \ne j$ (\emph{PMMS} when $\alpha = 1$); (ii)~\emph{global MMS} if $v_i(A_i) \ge \mu_i^n(M)$ for all $i \in N$; (iii)~\emph{$\EFXzero$} if $v_i(A_i) \ge v_i(A_j \setminus \{g\})$ for all $i \ne j, g \in A_j$~\cite{PlautRoughgarden2020}; (iv)~\emph{$\EPMMS$} if each $i$ admits a complete partition $Y^i$ with $Y^i_i = A_i$ and $v_i(A_i) \ge \mu_i^2(A_i \cup Y^i_j)$ for all $j \ne i$~\cite{FeldmanEtAl2026}; and (v)~\emph{groupwise MMS ($\GMMS$)} if $v_i(A_i)\ge\mu_i^{|J|}(\bigcup_{j\in J}A_j)$ for every $J\subseteq N$ and $i\in J$~\cite{BarmanEtAl2018}.
\end{definition}

\begin{figure*}[t]
\centering
\includegraphics[width=\textwidth]{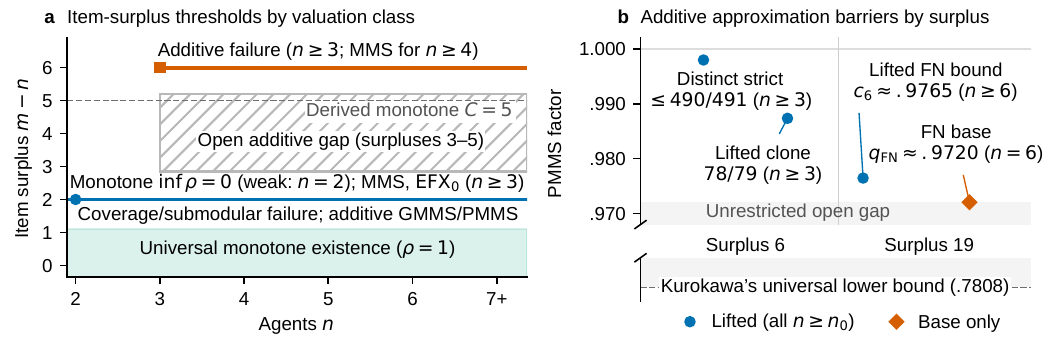}
\caption{(a) Coverage fails while additive PMMS holds at $m=n+2$, where the monotone infimum drops $1\to0$. Derived monotone $C=5$; for $n\ge3$, additive surpluses $3$--$5$ are open and obstructions start by $m=n+6$. (b) Kurokawa lower bound $(\sqrt{17}-1)/4$~\protect\cite{Kurokawa2017}; surplus $6$: strict rankings $490/491$, clone lifts $78/79$ and best $q_{\mathrm{Malek}}\approx .9870$, Wang's $(3,9)$ in Table~\ref{tab:additive-witnesses}; surplus $19$: Feldman--Nissan base $q_{\mathrm{FN}}$~\protect\cite{FeldmanNissan2026} and lift $c_6$ ($n\ge6$).}
\label{fig:landscape}
\end{figure*}

When $n = 1$, PMMS holds vacuously; when $n = 2$, PMMS equals global MMS. Because values are nonnegative, a zero benchmark makes the $\alpha$-PMMS inequality automatic. We omit such pairs from the ratio (as in \cite{Golz2026,Malek2026}): set $\rho(v, \calA) := \allowbreak \min_{i \ne j,\, \mu_i^2(A_i \cup A_j) > 0} \allowbreak \min\{1,\, v_i(A_i)/\mu_i^2(A_i \cup A_j)\}$ ($\min \emptyset = 1$) and $\rho(v) := \max_{\calA} \rho(v, \calA) \in [0,1]$, so $v$ admits $\alpha$-PMMS iff $\rho(v) \ge \alpha$. The \emph{PMMS nonexistence threshold} $m^\star_{\calV}(n) := \inf\{m \in \Nset : \exists\, v \in \calV \text{ on } (n,m),\, \rho(v) < 1\}$ ($\inf \emptyset = +\infty$, so $m^\star_{\calV}(1) = +\infty$) records the least counterexample size (larger $m$ permit padding; Figure~\ref{fig:landscape}).

We write $\Vmon^{\mathrm{strict}}$ for the subclass of $\Vmon$ consisting of strictly monotone valuations, so that every proper subset receives strictly less value.

\section{Exact Threshold $m^\star(n) = n + 2$ for Monotone and Coverage Valuations}
\label{sec:monotone}

\subsection{Universal Existence for $m \le n + 1$}
\label{sec:monotone-exists}

\begin{lemma}[Singleton-Rival Lemma]
\label{lem:singleton-rival}
For any monotone $v_i : 2^M \to \R$ and subsets $U, V \subseteq M$ with $|V| \le 1$, $\mu_i^2(U \cup V) \le v_i(U)$.
\end{lemma}

\begin{proof}
For any $T \subseteq U \cup V$, either $T \subseteq U$ ($v_i(T) \le v_i(U)$) or $V \subseteq T$ ($(U \cup V) \setminus T \subseteq U$, so $v_i((U \cup V) \setminus T) \le v_i(U)$). Taking $\min$ over sides and $\max$ over $T$ concludes.
\end{proof}

\begin{theorem}[Monotone Existence for $m \le n + 1$]
\label{thm:monotone-exists}
Every monotone profile (even unnormalised) with $n \ge 1$ and $0 \le m \le n + 1$ admits a complete PMMS allocation.
\end{theorem}

\begin{proof}
The case $n = 1$ is vacuous; assume $n \ge 2$. If $m \le n$, assign good $g < m$ to agent~$g$ and $\emptyset$ to agents $m, \dots, n-1$; every bundle has size $\le 1$, so Lemma~\ref{lem:singleton-rival} gives PMMS.

If $m = n + 1$, let agents $0, \dots, n-2$ sequentially draft an unallocated good $g_i \in \arg\max_{g} v_i(\{g\})$ (arbitrary tie-breaking), setting $A_i = \{g_i\}$, and give the remaining pair $L$ to agent $n-1$. Lemma~\ref{lem:singleton-rival} covers every rival $j < n-1$ ($|A_j| = 1$). For drafter $i < n-1$ against $n-1$, $|A_i \cup L| = 3$, so every bipartition $(T, (A_i \cup L)\setminus T)$ has a side $X$ with $|X| \le 1$: monotonicity handles $X = \emptyset$, equality handles $X = \{g_i\}$, and greedy availability handles $X = \{g\} \subseteq L$, giving $\mu_i^2(A_i \cup L) \le v_i(A_i)$.
\end{proof}

At $m\le n+1$ singleton drafting dominates every rival's cut, whereas at $m=n+2$ the additional good permits balanced two-vs-two pair cuts that exploit pair values on both sides of a partition, a structural shift the singleton argument cannot control.

\subsection{Sharp Nonexistence at $m = n + 2$ via $K_{2,2}$ Coverage}
\label{sec:monotone-sharp}

\begin{figure}[t]
\centering
\includegraphics[width=\columnwidth]{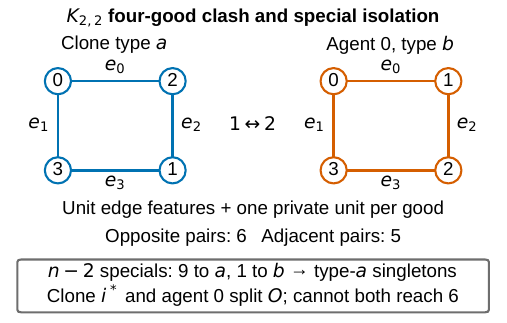}
\caption{The $1\leftrightarrow2$ swap changes the opposite pairs of the $K_{2,2}$ cycle. Singleton specials isolate agent~$0$ and clone~$i^*$ on the four old goods $O$ (Theorem~\ref{thm:coverage-sharp}).}
\label{fig:coverage-clash}
\end{figure}

The four-good clash is geometric (Figure~\ref{fig:coverage-clash}): old goods $O = [4]$ form a $4$-edge cycle with private units; swapping goods~$1,2$ between types~$a,b$ yields value~$6$ only on complementary pairs, so no split of $O$ gives both~$6$. Adding $n-2$ \emph{special goods} $D$ isolates agent~$0$ and one clone onto~$O$.

\begin{definition}[Weighted-coverage family $I_{\mathrm{cov}}(n)$]
\label{def:icov}
Fix $n \ge 2$ and $m := n + 2$, partitioning $M = O \sqcup D$ with $O = [4]$ and $D = \{4, \dots, n+1\}$. Agent~$0$ has type~$b$ ($\tau(0) = b$) and agents $1, \dots, n-1$ have type~$a$ ($\tau(i) = a$). On the universe $U = \{e_0^a,\dots,e_3^a\} \sqcup \{e_0^b,\dots,e_3^b\} \sqcup \{p_0,\dots,p_{m-1}\}$, each $g \in M$ covers its private feature $p_g$, and each $g \in O$ also covers $\{e_r^a : r \in E_a(g)\} \cup \{e_r^b : r \in E_b(g)\}$, where $E_a(0)=\{0,1\}$, $E_a(1)=\{2,3\}$, $E_a(2)=\{0,2\}$, $E_a(3)=\{1,3\}$, and $E_b$ swaps goods~$1,2$: $E_b(0)=\{0,1\}$, $E_b(1)=\{0,2\}$, $E_b(2)=\{2,3\}$, $E_b(3)=\{1,3\}$. Agent~$0$ weights $e_r^b$ and $p_g$ at~$1$ ($0$ on $e_r^a$); agents $i \ge 1$ weight $e_r^a$ and $p_g$ ($g \in O$) at~$1$, $p_d$ ($d \in D$) at~$9$, and $e_r^b$ at~$0$. Putting $w_i(g) = 9$ if $i \ge 1, g \in D$ and $1$ otherwise,
\begin{equation}
\label{eq:icov-val}
v_i(S) \;=\; \sum_{g \in S} w_i(g) \;+\; \Bigl|\bigcup_{g \in S \cap O} E_{\tau(i)}(g)\Bigr|.
\end{equation}
\end{definition}

Evaluating~\eqref{eq:icov-val} on $O$ (Appendix~\ref{app:monotone-table}) maps $\emptyset \mapsto 0$, singletons $\mapsto 3$, triples $\mapsto 7$, $O \mapsto 8$, complementary pairs $\mapsto 6$ ($\{0,1\},\{2,3\}$ for~$a$; $\{0,2\},\{1,3\}$ for~$b$), and each type's four cross pairs $\mapsto 5$. Thus: \textbf{(F1)}~$v_\tau(S) \le 8$ ($\le 6$ if $|S| \le 2$); \textbf{(F2)}~$\mu_a^2(O) = \mu_b^2(O) = 6$; and \textbf{(F3)}~no partition $(X, O\setminus X)$ gives $v_a(X) \ge 6$ and $v_b(O\setminus X) \ge 6$ ($|X| \ge 3 \Rightarrow v_b \le 3$; $X \in \{\{0,1\},\{2,3\}\} \Rightarrow v_b = 5$).

\begin{theorem}[Sharp Weighted-Coverage Nonexistence at $m = n + 2$]
\label{thm:coverage-sharp}
For every $n \ge 2$, $I_{\mathrm{cov}}(n) \in \Vcov$ is normalised, strictly monotone, submodular, and strictly nonadditive on $(n, n+2)$, with no complete PMMS allocation. Together with Theorem~\ref{thm:monotone-exists}, $m^\star_{\Vmon}(n) = m^\star_{\Vsub}(n) = m^\star_{\Vcov}(n) = n + 2$ for all $n \ge 2$.
\end{theorem}

\begin{proof}
Weighted coverage implies normalisation, monotonicity, and submodularity; $w_i(g) \ge 1$ gives strict monotonicity; and $v_a(\{0,2\}) = 5 < 6$ (likewise $v_b(\{0,1\}) = 5 < 6$) witnesses strict nonadditivity.

Suppose $\calA$ is a complete PMMS allocation of $I_{\mathrm{cov}}(n)$, and let $H := \{i : A_i \cap D \ne \emptyset\}$, $R := N \setminus H$.

\emph{Step 1.} Since $|D| = n - 2$, $|R| \ge 2$, so some type-$a$ clone $i^\star \in R$ ($i^\star \ne 0$) has $A_{i^\star} \subseteq O$ and $v_{i^\star}(A_{i^\star}) \le 8$ by~(F1).

\emph{Step 2.} Let $j \in H$ own $d \in D$ ($j \ne i^\star$). If $A_j$ contains another good $x \ne d$, splitting $S = A_{i^\star} \cup A_j$ into $\{d\}$ ($v_{i^\star} = 9 > 8$) and $S \setminus \{d\} \supseteq A_{i^\star} \cup \{x\}$ (strictly $> v_{i^\star}(A_{i^\star})$ by strict monotonicity) violates PMMS. Thus $A_j = \{d\}$ for all $d \in D$, so $|H| = n - 2$, $|R| = 2$, and $O \subseteq \bigcup_{i \in R} A_i$.

\emph{Step 3.} If $0 \in H$, then $A_0 = \{d\}$ has $v_0(A_0) = 1$, while some $j \in R$ holds at least two goods $x, y \in O$. Splitting $A_0 \cup A_j$ into $\{x\}$ and its complement ($\supseteq \{y\}$) yields both sides $\ge 3 > 1$, violating PMMS for $(0, j)$.

\emph{Step 4.} Hence $R = \{i^\star, 0\}$ and $(A_{i^\star}, A_0)$ partitions $O$; PMMS plus~(F2) forces $v_a(A_{i^\star}) \ge 6$ and $v_b(A_0) \ge 6$, contradicting~(F3).
\end{proof}

\paragraph{Global MMS coexistence and scaled coverage padding.}
\label{sec:monotone-mms-pad}

\begin{proposition}[Global MMS and $\EFXzero$ coexistence]
\label{prop:mms-coexistence}
For every $n \ge 3$, $I_{\mathrm{cov}}(n)$ admits the simultaneous global MMS and $\EFXzero$ allocation $A^\star_0 = \{2,3\}$, $A^\star_1 = \{0,1\}$, $A^\star_i = \{i+2\}$ ($2 \le i \le n-1$). At $n = 2$, $I_{\mathrm{cov}}(2)$ has no global MMS allocation ($\mu_0^2 = \mu_1^2 = 6$).
\end{proposition}

\begin{proof}
See Appendix~\ref{app:mms-counts}.
\end{proof}

Since $m=n+2\le n+3$, the instance $I_{\mathrm{cov}}(n)$ also admits complete $\EFXzero$ for every $n\ge2$~\cite[arXiv v2, Thm.~3]{Mahara2024}.

Unscaled unit padding on $I_{\mathrm{cov}}(2)$ restores four PMMS allocations at $(2,5)$ (Appendix~\ref{app:coverage-pad}); scaling by $r + 1$ preserves nonexistence and $n \ge 3$ MMS coexistence for all $m \ge n + 2$.

\begin{proposition}[Scaled Coverage Padding for $m \ge n + 2$]
\label{prop:coverage-padding}
For $n \ge 2$ and integer $r \ge 0$, adding $r$ unit-private-feature goods $P$ and scaling old weights by $W := r + 1$ ($v'_i(S) = W v_i(S \cap (O \cup D)) + |S \cap P|$) gives $v' \in \Vcov$ strictly monotone, submodular, and strictly nonadditive on $(n, n+2+r)$ with no PMMS allocation, and for $n \ge 3$ admitting global MMS via $A^\star_0 = \{2,3\}$, $A^\star_1 = \{0,1\} \cup P$, $A^\star_i = \{i+2\}$ ($i \ge 2$).
\end{proposition}

\begin{proof}
See Appendix~\ref{app:coverage-padding-proof}.
\end{proof}

\subsection{Monotone approximation and attainment}
\label{sec:monotone-approx}

\begin{theorem}[Power transforms and the sharp monotone infimum]
\label{thm:monotone-power}
For a finite nonnegative profile $v$ and $p>0$, define
$v_i^p(S)=(v_i(S))^p$. Every $d$-way share, $d\ge1$, and
every clipped PMMS score satisfy
\[
\begin{gathered}
 \mu_{i,v^p}^d(S)=(\mu_{i,v}^d(S))^p,\qquad
 \rho(v^p)=\rho(v)^p,\\
 \rho(v^p,\mathcal A)=\rho(v,\mathcal A)^p .
\end{gathered}
\]
Normalisation, monotonicity, strict monotonicity, and the sets of exact
MMS, GMMS, PMMS and $\mathrm{EFX}_0$ allocations are invariant.
For each $n\ge2$, the fixed-size infimum of $\rho$ in either the
normalised monotone or normalised strictly monotone class is $1$ for
$m\le n+1$ and $0$ for $m\ge n+2$. The zero infimum is approached by
strictly monotone integer-valued profiles admitting global MMS when
$n\ge3$. At $m=n+2$ they admit $\mathrm{EFX}_0$ for all $n\ge2$, jointly
with global MMS when $n\ge3$. Powers $0<p\le1$ preserve monotone
submodularity and finite nonnegative weighted coverage. Every $p>1$
destroys submodularity and weighted coverage in each row of these
coverage witnesses.
\end{theorem}
\begin{proof}
The power map fixes $0$ and $1$ and commutes with finite extrema.
It also commutes with capped division for positive denominators.
Zero benchmarks contribute the neutral score $1$. Order reflection
gives the exact fairness assertions. For small sizes apply
Theorem~\ref{thm:monotone-exists}. At larger sizes the coverage
obstruction and its scaled padding have $\rho<1$ by finiteness.
Their positive integer powers tend to score zero and preserve the
stated coexistence. For $p>1$, each coverage row has two singletons
of value $3W$ with union value $6W$, where $W$ is the padding scale
and $W=1$ at sharp size. Then $2(3W)^p<(6W)^p$.
Appendix~\ref{app:power-closure} proves the concave-power assertions.
\end{proof}

Theorem~\ref{thm:monotone-power} yields a discontinuous $1$-to-$0$ phase transition for normalised monotone valuations at $m=n+2$. Concave powers $0<p\le 1$ raise ratios towards $1$ inside $\Vsub$ and $\Vcov$, while convex powers $p>1$ leave both classes on our witnesses, so this argument gives no zero infimum for $\Vsub$, $\Vcov$, or $\Vadd$.

\begin{proposition}[Attainment of the monotone zero infimum]
\label{prop:zero-attainment}
Every normalised strictly monotone profile with $m\ge n$ has
$\rho(v)>0$. For $n=2$ and every $m\ge4$, some normalised monotone
profile has $\rho(v)=0$. For $n\ge3$ and $m=n+2$, every normalised
binary monotone profile admits complete PMMS, and every normalised
monotone profile has $\rho(v)>0$.
\end{proposition}
\begin{proof}
A nonempty bundle for each agent gives a positive score in the strict class; $n=2$ inherits the binary $(2,4)$ obstruction~\cite{BabichenkoEtAl2024,GhodsiEtAl2022}. For $n\ge3$ and $m=n+2$, a maximum matching on desirable singletons isolates $\ell$ residual agents whose zero-singleton pools force either a matched-singleton absorption ($\ell=2$) or three distinct quartet matchings ($\ell=3$) admitting a pair--triple solution; see Appendix~\ref{app:binary-threshold}.
\end{proof}

Binary support reduction equates $\rho(v)=0$ with binary PMMS nonexistence, yielding weak-monotone attainment at $n=2$, $m\ge4$~\cite{BabichenkoEtAl2024,GhodsiEtAl2022}, whereas Proposition~\ref{prop:zero-attainment} excludes zero attainment at $n\ge3$, $m=n+2$ despite the zero infimum; weak attainment for $n\ge3$ at surplus $\ge3$ remains open. For both $\Vcov$ and $\Vsub$ at $m=n+2$, $I_{\mathrm{cov}}(n)$ gives witness optima and class upper bounds $5/6$ ($n=2$) and $6/7$ ($n\ge3$; Appendix~\ref{app:icov-ratio}).

\section{Constant-Surplus Additive Nonexistence}
\label{sec:additive}

\subsection{Exact Additive Cloning and Positive Padding}
\label{sec:additive-clone}

Two additive agents always admit PMMS by cut-and-choose (agent~$0$ picks a $2$-way maximin split; agent~$1$ chooses her preferred half, getting $\ge \tfrac{1}{2}v_1(M) \ge \mu_1^2(M)$), so $m^\star_{\Vadd}(2) = +\infty$. For $n\ge3$, $n+3\le m^\star_{\Vadd}(n)\le n+6$, where the lower bound follows from $m\le n+2$~\cite[preprint]{AmanatidisMarkakisNtokos2020} and $n+6$ is an upper bound improving the derived $n(n+4\lceil n/2\rceil+1)$ bound for $n\ge4$~\cite{BeiEtAl2026,HeTao2026}, not a proved exact threshold. Theorem~\ref{thm:additive-clone} gives nonexistence with $[1,92]$ integer weights at $m=n+6$ and coexisting global MMS for $n\ge4$~\cite[Thm.~2]{Hummel2023}. Appendix~\ref{app:additive-witnesses} lists compact $(4,10)$ witnesses; the bounded-weight and strict-ranking families below use separate profiles.

\begin{lemma}[Strict-Positivity PMMS Implies $\EFXzero$; \protect\cite{CaragiannisEtAl2019}]
\label{lem:pmms-efx0}
Every complete PMMS allocation of $v \in \Vadd$ is $\EFXzero$.
\end{lemma}

\begin{proof}
If $v_i(A_i) < v_i(A_j \setminus \{g\})$ for $i \ne j, g \in A_j$, then $w_{i,g} > 0$ makes both parts of $(A_i \cup \{g\}, A_j \setminus \{g\})$ strictly $> v_i(A_i)$, contradicting PMMS.
\end{proof}

\paragraph{Additive cloning.}
Let $v^0$ be a positive real additive base with $n_0\ge2$ and
$m_0=|O|\ge n_0+1$ old goods. Write $w_t(g)=v_t^0(\{g\})$,
extend $w_t$ by summation, and set $S_0=w_0(O)$ and
$b_t=\min_{g\in O} w_t(g)$ for $t\ne0$. For $k\ge0$ add $k$
agents of indexed type $0$ and $k$ new goods $D$.
Each agent keeps its type's old row and values each special at $H$
for type $0$ and at $c_t$ for type $t\ne0$.

\begin{theorem}[Exact additive cloning]\label{thm:additive-clone}
In the additive cloning construction, assume
$H\ge S_0$ and $0<c_t<(\lceil m_0/n_0\rceil-1)b_t$ for every $t\ne0$.
Each complete PMMS lift allocation projects to a complete PMMS
allocation of the base, and every complete PMMS base allocation extends.
\end{theorem}
\begin{proof}
For $k=0$ use the identity. Positivity and $m>n$ force every bundle in
a PMMS allocation to be nonempty, since an empty agent could compare
against a bundle with two or more goods. Some clone holds no special.
The other $n-1$ nonempty bundles contain at most $k$ specials, so the
clone misses at least $n_0-1$ old goods and values its own bundle below
$S_0$. Against any bundle mixing a special with another good, separating
that special gives two sides strictly above the clone's utility.
The specials are therefore singleton bundles. Among the $n_0$ bundles
of old goods one contains at least $\lceil m_0/n_0\rceil$ goods.
A non-clone on a special could split against this bundle by placing
one old good with the special. The two sides exceed $c_t$ by
positivity and the assumed inequality. Thus removing the special
holders leaves one representative of every base type with its
comparisons unchanged. Conversely a base allocation extends by
assigning a singleton special to each added clone. Singleton rivals
are covered by Lemma~\ref{lem:singleton-rival}. A singleton clone
against an old bundle has a side without the special in every split,
of value at most $S_0\le H$.
\end{proof}

\begin{proposition}[Strictly Positive Integer Padding]
\label{prop:additive-padding}
If $v \in \Z_{>0}^{n \times m_0}$ has no PMMS allocation and $r \ge 0$ is an integer, then $v' \in \Z_{>0}^{n \times (m_0 + r)}$ with $w'_{i,g} = (r + 1) w_{i,g}$ ($g < m_0$) and $w'_{i,g} = 1$ ($g \ge m_0$) has no PMMS allocation.
\end{proposition}

\noindent See Appendix~\ref{app:additive-padding-proof} for the proof.

Unscaled padding ($W = 1, r = 1$) restores PMMS on both \citeauthor{Golz2026}~\shortcite{Golz2026} bases, while $W = 2$ leaves zero PMMS allocations (Appendix~\ref{app:additive-boundary}).

\begin{corollary}[Constant-surplus additive obstructions]
\label{cor:additive-linear}
For every $n\ge3$ and $m\ge n+6$, a positive integer additive profile
has no complete PMMS allocation. At $m=n+6$ the weights can all lie
in $[1,92]$, and for $n\ge4$ this profile also admits global MMS.
In particular $m^\star_{\Vadd}(n)\le n+6$.
\end{corollary}
\begin{proof}
Use the Section~3 matrix of \citeauthor{Golz2026}~\shortcite{Golz2026} (Appendix~\ref{app:additive-witnesses}, exact optimum $78/79$). Its row~$0$ has
$S_0=92$, the other row minima equal $2$, and all old entries
are at most $48$. Set $H=92$ and $c_1=c_2=1$ in
Theorem~\ref{thm:additive-clone}. Proposition~\ref{prop:additive-padding}
extends nonexistence to larger $m$. At equality use
\cite[Theorem~2]{Hummel2023} for global MMS.
\end{proof}

\subsection{Strict Ordinal Diversity}
\label{sec:strict-rankings}

\begin{theorem}[Uniform barrier with distinct strict rankings]
\label{thm:strict-rankings}
For every $n\ge3$ and $m\ge n+6$, put $k=n-3$, $r=m-n-6$,
$\Sigma_r=r(r+1)/2$, and $L=\max\{k+1,r+1,1001\Sigma_r+1\}$.
A single explicit positive integer additive profile $v$ has pairwise
distinct strict rankings, row rank $n$ over $\mathbb R$, and maximum
weight $O(m+r^2)$, of optimal order $\Theta(m)$ at $r=0$. It satisfies
\[
\begin{aligned}
\rho(v)\le C(L,r)&:=1-\frac{2L}{982L+\Sigma_r}\\
&<\frac{980981}{982983}<\frac{491}{492}<\frac{499}{500}.
\end{aligned}
\]
At $r=0$, $C(L,0)=490/491$.
\end{theorem}
\begin{proof}
Appendix~\ref{app:strict-rankings} gives bases $B_5,B_6$ with exact optima
$351/352,325/326$ and common clone cut $490/491$.
Above $C(L,r)$, every bundle has an old good or special, and the padded
cut isolates each special from other specials and old goods.
Non-clones cannot hold specials, so restriction to a perturbed base
gives a violating pair even after padding.
The $15309(2L)^3$ minor, cyclic special differences, and $\{5,6\}$ flip
give rank $n$. Strict integer rows require maximum weight at least $m$.
\end{proof}

Theorem~\ref{thm:strict-rankings} is independent of the bounded $[1,92]$ clones, since strict positive integer rows force $\max w\ge m$, and it rules out identical-clone and tie artefacts. Cloning row~$1$ of \citeauthor{Golz2026}~\shortcite[\S2]{Golz2026} exploits its $\{5,6\}$ tie for the $2k!\ge k+1$ orders even at $n\in\{4,5\}$ ($k\in\{1,2\}$), where small perturbations of tie-free clones fail. Non-explicit continuity perturbations of the lifts in Theorem~\ref{thm:approx-clone} already yield strict rankings and full-rank infimum bounds wherever tie blocks permit refinement ($n\ge6$ at surplus~$6$ or $19$), yet Theorem~\ref{thm:strict-rankings} supplies a single explicit polynomial-weight profile for every $n\ge3$, $m\ge n+6$ (Appendix~\ref{app:strict-rankings}), unlike the finite strict obstructions at $(3,15)$~\cite[Thm.~5.1]{FeldmanNissan2026} and $(3,12),(3,13),(3,9)$~\cite[Thm.~7 and Table~2]{Wang2026PolynomialEPMMS}.

\section{Approximation-Preserving Cloning and Quantitative Barriers}
\label{sec:approx}

\subsection{The Cut Guard and Fixed-Surplus Cloning}
\label{sec:approx-clone}

\begin{figure}[t]
\centering
\includegraphics[width=\columnwidth]{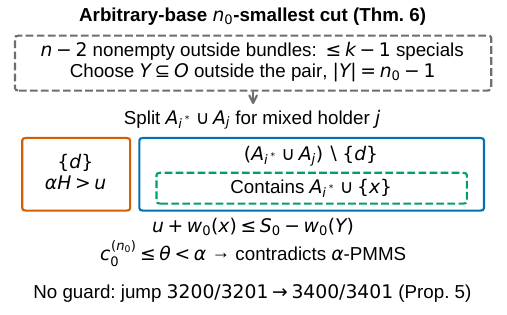}
\caption{The $n_0$-smallest cut bounds the mixed-bundle comparison in Theorem~\ref{thm:approx-clone}. Proposition~\ref{prop:cut-necessity} gives a lift with a higher optimum when the guard fails.}
\label{fig:cut-isolation}
\end{figure}

Finite unrestricted additive upper bounds, led by the $(6,25)$ obstruction at $q_{\mathrm{FN}}=(\sqrt{79}-5)/4\approx 0.97205$~\cite[Thm.~5.2]{FeldmanNissan2026} (surplus~$19$), do not automatically transfer to all $n\ge n_0$ at fixed surplus $m-n=m_0-n_0$. Quantitative cloning demands care: isolating a special~$d$ from a rival holding $d$ and $x\in O$ requires a special-free clone evaluator, nonempty outside bundles reserving $Y\subseteq O$ of size $n_0-1$ (Figure~\ref{fig:cut-isolation}), and both the singleton margin $u<\alpha H$ and the complement margin $u<\alpha(u+w_0(x))$. These conditions motivate the $n_0$-smallest cut guard $c_0^{(n_0)}(w_0,O)$ for $\theta\in(0,1]$ in Lemma~\ref{lem:approx-cut}.

\begin{lemma}[The $n_0$-smallest cut]\label{lem:approx-cut}
For a positive additive row $w$ on $O$ with $m_0\ge n_0+1$,
$n_0\ge2$, put $S=w(O)$ and order the goods $a_1,\ldots,a_{m_0}$ nondecreasingly by $s_h=w(a_h)$, counting ties. For $\theta\in[0,1]$ the inequality
\[
 (1-\theta)(S-w(Y))\le w(x)
\]
holds for every $Y\subseteq O$ with $|Y|=n_0-1$ and every
$x\in O\setminus Y$ if and only if
$\theta\ge 1-s_1/(S-\sum_{h=2}^{n_0}s_h)$.
For clone row~$0$ write the latter cut as $c_0^{(n_0)}(w_0,O)$.
\end{lemma}
\begin{proof}
Use $x=a_1$ and $Y=\{a_2,\ldots,a_{n_0}\}$ for necessity.
For sufficiency, if $a_1\notin Y$, the left side is at most $s_1$.
If $a_1\in Y$, replace it by $x$, apply the preceding bound to the
new set, and return to $Y$, increasing the left side by at most
$w(x)-s_1$.
\end{proof}

\begin{theorem}[Fixed-surplus threshold lifting]\label{thm:approx-clone}
In the additive cloning construction, let $0<\theta\le1$ satisfy
$\theta\ge c_0^{(n_0)}(w_0,O)$, and take $H\ge S_0/\theta$ and
$0<c_t\le\theta b_t$ for all $t\ne0$.
Every complete $\alpha$-PMMS lift allocation with $\theta<\alpha\le1$
projects to an $\alpha$-PMMS base allocation. Every complete
$\beta$-PMMS base allocation, $0\le\beta\le1$, extends. Thus if
$q=\rho(v^0)\le\theta$, the lift has $q\le\rho(v)\le\theta$,
with equality to $q$ when $\theta=q$. The surplus is $m_0-n_0$.
\end{theorem}
\begin{proof}
At $\theta=1$ the projection interval is empty and the upper bound is the universal score cap.
For $k=0$ use the identity. Otherwise all bundles in an $\alpha$-PMMS
allocation are nonempty by positivity, $\alpha>0$ and $m>n$.
Choose a special-free clone $i$ of utility $u=w_0(A_i)$. If a rival $j$ has a
special $d$ and another good $x$, test the split $\{d\}$ against its
full complement in the pair pool. The singleton satisfies
$\alpha H>S_0\ge u$. If $x$ is special, the complement does too.
Otherwise the $n-2$ outside bundles contain at most $k-1$ specials,
so they contain a set $Y$ of $n_0-1$ old goods. Then
$u+w_0(x)\le S_0-w_0(Y)$ and Lemma~\ref{lem:approx-cut} gives
$u\le\theta(u+w_0(x))<\alpha(u+w_0(x))$.
The complement contains $A_i\cup\{x\}$ and hence gives a violation.
Once all specials are singletons, some residual bundle has at least
two old goods. A non-clone holding a special can split its pool
against that bundle into two parts each containing an old good,
contradicting $\alpha b_t>c_t$. The residual agents therefore
represent the base types and their comparisons are unchanged.
For extension use the same allocation and share bounds as in
Theorem~\ref{thm:additive-clone}, since $H\ge S_0$ and $\beta\le1$.
\end{proof}

\subsection{Cut Guard Scope, Approximate Padding, and Barriers}
\label{sec:approx-padding}

\begin{proposition}[Scope of the cut guard]\label{prop:cut-necessity}
Without the cut guard, the other threshold-lift hypotheses can hold
at the base optimum $3200/3201$ while a clone has optimum $3400/3401$.
There is also a base of optimum $155/157$ whose three row cuts
all exceed its optimum, yet cloning any one row to four agents
with $H$ twice its old total and unit cheap specials retains $155/157$.
\end{proposition}
\begin{proof}
Appendix~\ref{app:cut-counterexample} gives the two matrices,
cloning parameters, and exact finite enumerations.
\end{proof}

\begin{theorem}[Positive approximate padding]\label{thm:approx-padding}
Let a positive integer additive profile have $\rho\le\theta<1$ ($\theta\in[0,1)$).
For every integer $r\ge0$ and $\alpha\in(\theta,1]$, scaling its old weights
by a sufficiently large positive integer $W$ and appending $r$ unit
goods gives a positive integer profile without $\alpha$-PMMS.
\end{theorem}
\begin{proof}
See Appendix~\ref{app:approx-padding-proof}.
\end{proof}

At base surplus $m=n+m_0-n_0$, Theorem~\ref{thm:approx-clone} yields a single profile that works uniformly for every $\alpha>\theta$. Above base surplus, Theorem~\ref{thm:approx-padding} supplies target-dependent profiles $v_\alpha$, whose sufficient scale may diverge as $\alpha\downarrow\theta$ when $r>0$, as Proposition~\ref{prop:finite-scale-jump} illustrates, so the guarantee is not uniform in the target.

\begin{proposition}[A finite-scale jump]\label{prop:finite-scale-jump}
Scale the G\"olz Section~3 profile by an integer $W\ge1$ and append
one unit good. Its optimum is $1$ at $W=1$ and $(78W+1)/(79W)$
for every $W\ge2$.
\end{proposition}
\begin{proof}
Appendix~\ref{app:finite-scale} gives the $W=1$ witness and the
complete lexicographic polynomial certificate for all $W\ge2$.
\end{proof}

\begin{corollary}[Fixed-surplus approximation barriers]
\label{cor:approx-instantiations}
At every $n\ge3$ and $m=n+6$, positive integer additive instances
attain each of the separate optima $78/79$, $q_{\mathrm L}\approx
0.987032$, and $q_{\mathrm{Malek}}\approx0.987019$.
Each bounds the positive integer infimum at every $m\ge n+6$.
At every $n\ge6$ and $m=n+19$, some strictly positive real additive
profile has optimum at most
$c_6=(4\sqrt{79}-17)/19\approx0.976462$. For every $n\ge6$
and $m\ge n+19$, the positive integer infimum is at most $c_6$.
\end{corollary}
\begin{proof}
Appendix~\ref{app:lift-instantiations} gives the qualifying rows,
exact base optima, and the positive integer approximation argument.
\end{proof}

Corollary~\ref{cor:approx-instantiations} yields comparative fixed-surplus bounds rather than class optima. At surplus~$6$, three bases satisfy the cut guard for every $n\ge3$, with the archival details of \citeauthor{Malek2026}~\shortcite{Malek2026} and the three failed cuts of \citeauthor{Wang2026PolynomialEPMMS}~\shortcite[Table~2]{Wang2026PolynomialEPMMS} recorded in Appendix~\ref{app:approx}. At surplus~$19$, both Feldman--Nissan row types share identical order statistics and denominator~$19$, so Theorem~\ref{thm:approx-clone} leaves certified upper-bound slack $c_6-q_{\mathrm{FN}}=3(1-q_{\mathrm{FN}})/19\approx 0.00441$; retaining $q_{\mathrm{FN}}$ for $n>6$ and lifting Wang's base remain open.

\section{Discussion and Open Problems}
\label{sec:discussion}

Monotone PMMS ratios are sensitive to power maps $v^p$: the exact fairness guarantee is ordinal, depending only on each agent's ordering of bundles and hence invariant under any monotone reweighting of values, whereas the ratios themselves track cardinal spacing. Convex powers ($p>1$) violate diminishing returns on $I_{\mathrm{cov}}(n)$, excluding this sequence from $\Vsub$ and $\Vcov$, whose exact infima remain open. Fixing the surplus $m-n$ isolates the scarcity regime separating PMMS from monotone MMS~\cite[Thm.~1]{Feige2026FewItems} and additive EFX~\cite{ChaudhuryGargMehlhorn2024,AlkassarFouzMehlhorn2026}, leaving $m^\star_{\Vadd}(n)\in[n+3,n+6]$ for $n\ge3$; the external $(3,\le8)$ release-candidate~\cite{EvidencePress2026} and uncertified $(4,\le7)$ satisfiability modulo theories (SMT)~\cite{IRSI2026PMMS} checks remain qualified. The cut guard is sufficient for family-level lifting rather than instance-wise necessary (Proposition~\ref{prop:cut-necessity}), and generic lifting can leave slack in the certified upper bound, such as $c_6-q_{\mathrm{FN}}=3(1-q_{\mathrm{FN}})/19$. Theorem~\ref{thm:strict-rankings} rules out identical-clone artefacts, giving a uniform barrier with distinct strict rankings and full rank for all $n\ge3$, $m\ge n+6$.

Core threshold, integer-power nonexistence, fixed-price $(3,9)$-based additive cloning, and local cut and barrier inequalities are formally checked in Lean~4 under standard axioms; arbitrary-base projection, strict-ranking and rank proofs, concave power closure, and $n\ge3$ binary nonattainment remain analytic, while finite optima and the parametric padding certificate use exact Python~3 replay~\cite{GeistPeters2017}. Appendices~A--C and the supplementary material give proofs, scripts, and review scope.

Four problems remain open. First, locate $m^\star_{\Vadd}(n)$ within $[n+3,n+6]$, resolving $(4,8)$ and $(4,9)$. Second, narrow $(\sqrt{17}-1)/4$ to $q_{\mathrm{FN}}$~\cite{Kurokawa2017,FeldmanNissan2026}, sharpen the surplus-$6$ and surplus-$19$ barriers, and decide whether a fixed positive integer instance at larger surplus can reach at most the transferred base endpoint. Third, determine the $\Vsub$ and $\Vcov$ infima at $m=n+2$ (upper bounds $5/6$ for $n=2$, $6/7$ for $n\ge3$, Appendix~\ref{app:icov-ratio}) and unconditional weak-monotone zero attainment for $n\ge3$ with surplus $\ge3$. Fourth, decide whether distinct full-rank strict rankings admit a uniform barrier below one with $O(m)$ weights when $m/n$ is bounded and $r=\omega(\sqrt{m})$, whereas round-robin EF1 forces $\Omega(m^2/n)$ weights as $m/n\to\infty$ (Appendix~\ref{app:strict-rankings}), or an explicit $O(m)$-weight surplus-$6$ family attaining at most $78/79$ for all $n\ge3$, including $n=4,5$.

\section*{Generative AI Usage Disclosure}
\noindent\textbf{AI tools were used in several stages of this research, including academic language polishing, literature discovery, research ideation and execution. 
The authors take full responsibility for the content, correctness and originality of this work.}

\appendix
\begingroup
\setcounter{table}{0}
\renewcommand{\thetable}{A.\arabic{table}}
\section{Supplementary Details for Section~\ref{sec:monotone} (Monotone and Coverage Threshold)}
\label{app:monotone}

Appendix~A collects the deferred material: exact coverage ratio calculations, a proof that concave powers $0<p\le1$ preserve submodularity and weighted coverage, and the binary support and matching proof establishing that the zero infimum is unattained for normalised monotone valuations when $n\ge3$ and $m=n+2$, together with the scaled coverage padding proof. Surplus-three solver checks remain conditional on the stated uncertified outputs and do not extend unconditionally beyond surplus two.

\subsection{Full $16$-Subset Table and Feature Representation of $I_{\mathrm{cov}}(n)$}
\label{app:monotone-table}

Recall from Definition~\ref{def:icov} that $O = \{0,1,2,3\}$, $D = \{4,\dots,n+1\}$, and each good $g \in O$ covers its private unit feature $p_g$ together with two type-$a$ $K_{2,2}$ edges $E_a(g)$ and two type-$b$ $K_{2,2}$ edges $E_b(g)$:
\[
\begin{array}{c|cccc}
\text{Good } g \in O & 0 & 1 & 2 & 3 \\ \midrule
E_a(g) & \{0,1\} & \{2,3\} & \{0,2\} & \{1,3\} \\
E_b(g) & \{0,1\} & \{0,2\} & \{2,3\} & \{1,3\}
\end{array}
\]
Evaluating $v_\tau(S) = |S| + |\bigcup_{g \in S} E_\tau(g)|$ over all $2^4 = 16$ subsets $S \subseteq O$ yields Table~\ref{tab:app-icov16}.

\subsection{Exact Global MMS Partitions and Finite Censuses}
\label{app:mms-counts}

\begin{proof}
Under $\calA^\star$, utilities are $(5, 6, 9, \dots, 9)$. For $i \ge 1$, every $n$-partition has $\ge 2$ parts in $O$, one of size $\le 2$ (value $\le 6$ by~(F1)), attained by $(\{0,1\},\{2,3\},\{4\},\dots,\{n+1\})$, so $\mu_i^n(M) = 6 \le v_i(A^\star_i)$. For agent~$0$ ($n \ge 3$), $m = n+2 < 2n$ forces some part of size $\le 1$ (value $\le 3 < 5 = v_0(A^\star_0)$), giving coexistence. Removing any item from a rival bundle leaves at most one old good, worth at most $3$, or the empty set, so $\calA^\star$ is $\EFXzero$. At $n = 2$, MMS equals PMMS, ruling out MMS by Theorem~\ref{thm:coverage-sharp} (clarifying \citeauthor{ByrkaMalinkaPonitka2026}~\shortcite[Proposition~3.1]{ByrkaMalinkaPonitka2026} at $n = 2$).
\end{proof}

Exact global shares are $\mu_i^n(M) = 6$ for $i \ge 1$, and $\mu_0^n(M) = 3$ ($n \in \{3,4,5\}$), $2$ ($n = 6$), $1$ ($n \ge 7$). More precisely, reaching integer value $t \in \{1,2,3\}$ outside $O$ requires $\ge t$ specials, so at most $4 + \lfloor(n-2)/t\rfloor$ parts reach $t$; this is $\ge n$ iff $n \le 5$ ($t=3$), $n \le 6$ ($t=2$), or $n \ge 3$ ($t=1$), with matching partitions below.

To complete the matching lower bounds in Proposition~\ref{prop:mms-coexistence} for agent~$0$ (type~$b$), note that each old good has value~$3$ and each special good has value~$1$, with $|O| = 4$ and $|D| = n - 2$:
\begin{itemize}
\item $n = 3$ ($|D| = 1$): $(\{0\}, \{1\}, \{2, 3, 4\})$ has $v_0$-values $(3, 3, 6)$, attaining $\min = 3$.
\item $n = 4$ ($|D| = 2$): $(\{0\}, \{1\}, \{2\}, \{3, 4, 5\})$ has $v_0$-values $(3, 3, 3, 5)$, attaining $\min = 3$.
\item $n = 5$ ($|D| = 3$): $(\{0\}, \{1\}, \{2\}, \{3\}, \{4, 5, 6\})$ has $v_0$-values $(3, 3, 3, 3, 3)$, attaining $\min = 3$.
\item $n = 6$ ($|D| = 4$): $(\{0\}, \{1\}, \{2\}, \{3\}, \{4, 5\}, \{6, 7\})$ has $v_0$-values $(3, 3, 3, 3, 2, 2)$, attaining $\min = 2$.
\item $n \ge 7$: any partition into $n$ nonempty parts has minimum value $\ge 1$ by strict positivity of $w_0(g) = 1$, matching the counting upper bound $\mu_0^n(M) < 2$ since $4 + \lfloor(n-2)/2\rfloor < n$ for $n \ge 7$.
\end{itemize}

\begin{table}[bp]
\centering
\small
\begin{tabular}{@{}lrr@{\qquad}lrr@{}}
\toprule
$S \subseteq O$ & $v_a(S)$ & $v_b(S)$ & $S \subseteq O$ & $v_a(S)$ & $v_b(S)$ \\
\midrule
$\emptyset$ & $0$ & $0$ & $\{1,3\}$ & $5$ & $\mathbf{6}$ \\
$\{0\}$ & $3$ & $3$ & $\{2,3\}$ & $\mathbf{6}$ & $5$ \\
$\{1\}$ & $3$ & $3$ & $\{0,1,2\}$ & $7$ & $7$ \\
$\{2\}$ & $3$ & $3$ & $\{0,1,3\}$ & $7$ & $7$ \\
$\{3\}$ & $3$ & $3$ & $\{0,2,3\}$ & $7$ & $7$ \\
$\{0,1\}$ & $\mathbf{6}$ & $5$ & $\{1,2,3\}$ & $7$ & $7$ \\
$\{0,2\}$ & $5$ & $\mathbf{6}$ & $\{0,1,2,3\}$ & $8$ & $8$ \\
$\{0,3\}$ & $5$ & $5$ & & & \\
$\{1,2\}$ & $5$ & $5$ & & & \\
\bottomrule
\end{tabular}
\caption{Complete valuation table on $O = \{0,1,2,3\}$ for types~$a$ and~$b$ in $I_{\mathrm{cov}}(n)$. Bold entries mark the two favoured complementary pairs of value~$6$ for each type.}

\label{tab:app-icov16}
\end{table}
Independent exhaustive enumeration of $I_{\mathrm{cov}}(n)$ for $n \in \{2,3,4,5\}$ verifies zero PMMS allocations at every size, exact submodularity on all subset pairs, and exact counts of global MMS and $\EFXzero$ allocations (Table~\ref{tab:app-icov-census}).

\begin{table}[htbp]
\centering
\small
\setlength{\tabcolsep}{3pt}
\begin{tabular}{@{}rrrrrr@{}}
\toprule
$(n,m)$ & Allocs & PMMS & MMS shares & MMS & $\EFXzero$ \\
\midrule
$(2,4)$ & $16$ & $0$ & $(6,6)$ & $0$ & $6$ \\
$(3,5)$ & $243$ & $0$ & $(3,6,6)$ & $20$ & $12$ \\
$(4,6)$ & $4{,}096$ & $0$ & $(3,6,6,6)$ & $84$ & $36$ \\
$(5,7)$ & $78{,}125$ & $0$ & $(3,6,6,6,6)$ & $432$ & $144$ \\
\bottomrule
\end{tabular}
\caption{Exhaustive finite census of $I_{\mathrm{cov}}(n)$ for $n \in \{2,3,4,5\}$ (Tier~4 exact integer check matching the Lean~4 witness).}
\label{tab:app-icov-census}
\end{table}

\subsection{Unscaled Unit-Padding Restoration at $(2,5)$ and Scaled Padded MMS Checks}
\label{app:coverage-pad}

If a single unit-weight private good $g = 4$ is appended to $I_{\mathrm{cov}}(2)$ \emph{without} rescaling old feature weights, then $\mu_0^2([5]) = \mu_1^2([5]) = 6$, and exactly four complete allocations satisfy PMMS (bundle masks in decimal, bit $g$ representing good~$g$):
\begin{itemize}
\item $(\{0,2\},\, \{1,3,4\})$ (masks $(5, 26)$, utilities $(6, 6)$);
\item $(\{1,3\},\, \{0,2,4\})$ (masks $(10, 21)$, utilities $(6, 6)$);
\item $(\{0,1,4\},\, \{2,3\})$ (masks $(19, 12)$, utilities $(6, 6)$);
\item $(\{2,3,4\},\, \{0,1\})$ (masks $(28, 3)$, utilities $(6, 6)$).
\end{itemize}
By contrast, applying Proposition~\ref{prop:coverage-padding} with $W = r + 1 = 2$ at $(2,5)$ yields two-way shares $(12,12)$ and $0$ PMMS allocations across all $32$ assignments. For $n = 3$, exhaustive enumeration of the scaled padded instance confirms global MMS coexistence: at $(n,r) = (3,1)$ ($729$ assignments), exact global MMS shares are $(7,12,12)$, $\calA^\star$ realises $(10,13,18)$, and $28$ global MMS allocations exist; at $(n,r) = (3,2)$ ($2{,}187$ assignments), exact shares are $(11,19,19)$, $\calA^\star$ realises $(15,20,27)$, and $28$ global MMS allocations exist.

\subsection{Implicit $C = 5$ Resolution of Open Problem~2}
\label{app:implicit-c5}

For completeness, we record the elementary derivation showing why Open Problem~2 in the extended preprint (arXiv:2507.14957v2) of \citeauthor{ByrkaMalinkaPonitka2026}~\shortcite{ByrkaMalinkaPonitka2026} already has a solution with $C=5$ from prior literature:
\begin{itemize}
\item For every $n \ge 3$ and $m \ge n + 5$, \citeauthor{AkramiEtAl2026}~\shortcite[Theorem~1.3]{AkramiEtAl2026} construct a normalised monotone (weighted-coverage) instance $v$ admitting no $\EFXzero$ allocation. Because there are finitely many complete allocations $\calA$ and each violates $\EFXzero$ strictly for some $(i, j, g \in A_j)$, the minimum violation gap $\delta := \min_{\calA} \max_{i \ne j,\, g \in A_j} (v_i(A_j \setminus \{g\}) - v_i(A_i))$ is strictly positive. Setting $\tilde{v}_i(S) := v_i(S) + \varepsilon |S|$ with $0 < \varepsilon < \delta / m$ preserves weighted coverage and strict $\EFXzero$ nonexistence while making every $\tilde{v}_i$ strictly monotone. By the argument of Lemma~\ref{lem:pmms-efx0} (which uses only strict monotonicity), every PMMS allocation of $\tilde{v}$ is $\EFXzero$, so $\tilde{v}$ admits no complete PMMS allocation.

\item For $n = 2$, \citeauthor{ByrkaMalinkaPonitka2026}~\shortcite[Proposition~3.1]{ByrkaMalinkaPonitka2026} provide a $4$-good monotone instance without PMMS; appending $3$ dummy goods of zero marginal value yields a $7$-good ($= 2 + 5$) monotone instance without PMMS. At $n=2$ the original benchmark is $k+1=3$ and PMMS equals global MMS. The published MMS coexistence clause of Proposition~3.1 states $n\ge2$ and requires the qualification $n\ge3$.
\end{itemize}
This implicit $C = 5$ argument does not give sharpness ($C = 2$) and does not automatically preserve global MMS coexistence for $n \ge 3$, both of which are established directly by Theorem~\ref{thm:coverage-sharp} and Proposition~\ref{prop:mms-coexistence}.

\subsection{Exact Approximation Optimum of $I_{\mathrm{cov}}(n)$}
\label{app:icov-ratio}

\begin{proposition}[Exact $\alpha$-PMMS Ratio of $I_{\mathrm{cov}}(n)$]
\label{prop:icov-ratio}
For $I_{\mathrm{cov}}(n)$, $\rho(I_{\mathrm{cov}}(2)) = 5/6$ and $\rho(I_{\mathrm{cov}}(n)) = 6/7$ for every $n \ge 3$.
\end{proposition}

\begin{proof}
At $n = 2$, $M = O$: $( \{0,1\}, \{2,3\} )$ gives utilities $(5, 6)$ against benchmarks $(6, 6)$, attaining $5/6$, while by~(F2)--(F3) every partition gives some agent $\le 5$ against benchmark~$6$, so $\rho(I_{\mathrm{cov}}(2)) = 5/6$.

For $n \ge 3$, consider the mixed-holder allocation $A_0 = \{3\}$, $A_1 = \{0,1\}$, $A_2 = \{2, 4\}$, and $A_i = \{i+2\}$ ($3 \le i \le n-1$), with utilities $(3, 6, 12, 9, \dots, 9)$. By Lemma~\ref{lem:singleton-rival}, every pair with a singleton rival achieves ratio~$1$. For agent~$0$ against $A_1$ and $A_2$, both pools have benchmark~$3 = v_0(A_0)$ (since $v_0(\{3\}) = 3$, $|O \cap (A_0 \cup A_1)| = 3$ has no split with two pairs, and $\{3,2,4\}$ splits at most into $\{2\}$ vs.\ $\{3,4\}$ of values $3, 4$, or $\{3\}$ vs.\ $\{2,4\}$ of values $3, 4$). For agent~$2$ ($v_2 = 12$), every bipartition of $A_2 \cup A_1 = \{0,1,2,4\}$ has a special-free side of value $\le 7 < 12$; for agent~$1$ ($v_1 = 6$), splitting $\{0,1,2,4\}$ into $\{4\}$ (value~$9$) and $\{0,1,2\}$ (value~$7$) gives $\mu_1^2(A_1 \cup A_2) = 7$, attaining $6/7$. For any singleton special holder $i \ge 3$ ($v_i = 9$) against $A_1$ or $A_2$, any split has a side without $d_i$ of value $\le 8$ (against $A_1$) or has either a special-free side $\subseteq \{2\}$ (value $\le 3$) or a singleton-special side (value~$9$, against $A_2$). Hence $\rho(I_{\mathrm{cov}}(n)) \ge 6/7$.

Conversely, fix $\alpha \in (6/7, 1]$ and suppose $\calA$ is $\alpha$-PMMS. Strict positivity and $m>n$ force all bundles nonempty at positive score: an empty agent would face a bundle with at least two goods and a positive benchmark. Take a special-free type-$a$ clone $i^\star$ ($v_{i^\star}(A_{i^\star}) \le 8$). If a rival $j$ holds $\ge 2$ specials, the remaining $n - 2$ nonempty bundles hold at most $n - 4$ specials and hence $\ge 2$ old goods, so $|A_{i^\star}| \le 2$ ($v_{i^\star} \le 6$), while putting one special on each side gives $\mu_{i^\star}^2 \ge 9$, violating $\alpha > 6/7$. If a rival $j$ holds one special $d$ and an old good $x \in O$, the $n - 2$ outside bundles contain at most $n - 3$ specials and hence $\ge 1$ old good, so $|A_{i^\star} \cup \{x\}| \le 3$ and $|A_{i^\star}| \le 2$; splitting $A_{i^\star} \cup A_j$ into $\{d\}$ ($9$) and its complement ($\supseteq A_{i^\star} \cup \{x\}$, value $\ge v_{i^\star}(A_{i^\star}) + 1$ by strict monotonicity and integrality) gives ratio $\le u / (u+1)$ with $u \le 6$, hence $\le 6/7 < \alpha$, contradiction. Thus every special is a singleton. Agent~$0$ cannot hold a special (else a residual bundle holds $\ge 2$ old goods, giving benchmark $\ge 3$ against $v_0 = 1$, ratio $\le 1/3 < 6/7$), so agent~$0$ and $i^\star$ partition $O$ and by~(F2)--(F3) achieve ratio $\le 5/6 < 6/7$, contradiction. Exact enumeration confirms $\rho(I_{\mathrm{cov}}(n)) = 6/7$ at $n = 3, 4$ (verified by the supplementary exact-arithmetic script).
\end{proof}

\subsection{Concave powers}\label{app:power-closure}
Let $f(x)=x^p$ with $0<p\le1$. For $S\subseteq T$ and $g\notin T$,
write $x=v(S)\le y=v(T)$ and let $a\ge b\ge0$ be the corresponding
marginals of $g$. Then $f(x+a)-f(x)\ge f(x+b)-f(x)\ge f(y+b)-f(y)$
by monotonicity and concavity, giving diminishing returns.
For coverage the case $p=1$ is immediate. For $0<p<1$, use the classical Bernstein integral representation
$x^p=C_p\int_0^\infty (1-e^{-zx})z^{-1-p}\,dz$, with $C_p>0$
chosen at $x=1$. In a representation of $v_i$, retain each feature
$e$ independently with probability $1-e^{-z\lambda_{ie}}$,
writing $F_z$ for the retained set. A nonempty subset $F$ of the
original features defines a new feature covered by any good covering
an element of $F$. Give it weight
$C_p\int_0^\infty\Pr(F_z=F)z^{-1-p}\,dz$ in row $i$.
The integral is finite since the integrand probability is bounded
by $1-\exp(-z\sum_e\lambda_{ie})$. Summing over subsets intersecting
the union of features covered by a bundle gives its powered value.

\subsection{Binary reduction and matching}\label{app:binary-threshold}
Set $u_i(S)=\mathbf{1}\{v_i(S)>0\}$. A pool has positive share in $v_i$
exactly when its share in $u_i$ is $1$. Therefore an allocation has
positive score exactly when it satisfies PMMS in $u$. With two agents,
use the complementary-pair example of \cite{BabichenkoEtAl2024,GhodsiEtAl2022}.
On goods $0,1,2,3$, the types desire any superset of $01$ or $23$, and
of $02$ or $13$, respectively. Both full-pool shares equal $1$.
In any four-good pool with no desirable singleton, a split with a side of size at most one contributes zero to the two-way share. No balanced
split satisfies both agents. Ignored goods preserve all comparisons.

For $n\ge3,m=n+2$, take a maximum matching to desirable singleton
goods. Allocate the matched goods to their matched agents. Write
$\ell$ for the number of unmatched agents and $Q$ for the $\ell+2$
unmatched goods. No unmatched agent desires any singleton in $Q$.
Matched agents already have value $1$, singleton rivals impose no
constraint, and pools in $Q$ of size at most three have share zero.
If $\ell=0$, distribute the leftovers arbitrarily. If $\ell=1$, give
all three to the unmatched agent.
If $\ell=2$, use a PMMS partition of $Q$ if available. Otherwise both
shares are $1$. Choose complementary desirable pairs $X,Y$ for
one unmatched agent. Both are undesirable to the other, since a
desirable half for that agent would give a PMMS partition. Give $X$
to its desiring agent and add $Y$ to a matched agent's singleton.
The remaining agent is empty. Its comparisons against $X$ and
against the enlarged matched bundle have zero benchmarks. In each
split of the enlarged bundle one side lies inside the undesirable
half $Y$, even if the empty agent desires the matched singleton.

For $\ell\ge3$, if two unmatched agents can share a quartet as two
PMMS pairs, do so and give each other unmatched agent a singleton.
All additional constraints follow from the small-pool and singleton
observations. Otherwise, on every quartet, each unmatched agent has
a perfect matching into desirable pairs. Indeed, a zero-share agent
could take the complement of a desirable pair of the other agent,
or either pair if both shares were zero. Moreover, no two agents
share a desirable perfect matching, since it would satisfy both.
There are only three perfect matchings, so this case forces
$\ell=3$. Every triple in the five unmatched goods contains a pair
desirable to each given unmatched agent, as seen by extending
the triple to a quartet. Give a desirable pair to one agent, the
complementary triple to another, and nothing to the third.
The empty agent has zero benchmarks: every split of the triple leaves a side with at most one good, which it values at zero. The other two have value $1$.

\paragraph{CONDITIONAL (uncertified solver output).}
The surplus-three extension of Proposition~\ref{prop:zero-attainment}
for $n\ge3$ depends on two Z3 UNSAT outputs without independent proof
certificates: the full $(3,6)$ binary census and the restricted $(4,7)$
census with zero-valued singletons and candidate bundles of size at most
two. The optional script \path{optional_z3_surplus3_check.py} replays these conditional, uncertified outputs. With three agents left after singleton matching, the first census
applies directly. With at least four agents left, use the second census
on a seven-good subinstance and give every remaining unmatched agent a
singleton. Those agents face pools of at most three unmatched goods,
whose benchmarks vanish. With at most two unmatched agents, the
small-residual argument uses at most five goods. For two unmatched
agents with no PMMS split, a desirable bipartition has two
undesirable halves for the other agent. Merge one half into a
matched singleton, as above.

\subsection{Coverage padding proof}\label{app:coverage-padding-proof}
\begin{proof}
Positive scaling and disjoint unit features preserve all valuation properties. Restricting any allocation $\calA$ to $O \cup D$ gives (Theorem~\ref{thm:coverage-sharp}) a pair $(i,j)$ and split $T \subseteq A^0_i \cup A^0_j$ with integer $u := v_i(A^0_i)$ and $L := \min\{v_i(T), v_i((A^0_i \cup A^0_j)\setminus T)\} \ge u + 1$; extending $(T, (A^0_i \cup A^0_j)\setminus T)$ by distributing $(A_i \cup A_j) \cap P$ arbitrarily makes both sides $\ge WL > Wu + r \ge v'_i(A_i)$. For $n \ge 3$, deleting $P$ from any $n$-partition gives $\mu_i'^n(M') \le W \mu_i^n(O \cup D) + r$, bounded by $3W + r < 5W = v'_0(A^\star_0)$ and $6W + r = v'_1(A^\star_1) < 9W = v'_i(A^\star_i)$ ($i \ge 2$).
\end{proof}

\endgroup
\setcounter{table}{1}
\section{Supplementary Details for Section~\ref{sec:additive} (Additive Witnesses and Boundary Checks)}
\label{app:additive}

Appendix~B collects the explicit additive witness archive summarised in Table~\ref{tab:additive-witnesses}, together with compact four-agent witnesses, exact enumeration censuses and boundary checks. It also supplies the full proof of Theorem~\ref{thm:strict-rankings}, which establishes pairwise distinct strict rankings, full row rank~$n$, maximum weight $O(m+r^2)$, optimal $\Theta(m)$ at $m=n+6$, and the uniform barrier $\rho\le 490/491$ at $r=0$ and $\rho<491/492$ for all $r\ge0$, kept separate from the bounded $[1,92]$ clone family, and concludes with the proof of Proposition~\ref{prop:additive-padding}.

\subsection{Explicit Base and Four-Agent Additive Matrices}
\label{app:additive-witnesses}

\begin{proposition}[Compact and Distinct-Row $(4,10)$ Witnesses]
\label{prop:compact-four-agent}
Positive integer $(4,10)$ profiles without PMMS exist with: (i)~max weight~$48$ (G\"olz~\S3 clone, $H = 35$), optimum $78/79$, $11{,}322$ EPMMS, $840$ $\EFXzero$ (adjacent $H = 34$ restores PMMS at $(4,10),(5,11)$); and (ii)~four distinct rows, max weight~$200$, optimum $190/191$, $7{,}332$ EPMMS, $168$ $\EFXzero$.
\end{proposition}

We list the exact verified integer matrices cited in Section~\ref{sec:additive} and Table~\ref{tab:additive-witnesses}. In every witness below, bundle masks are bitmasks over goods $0, \dots, m-1$ (bit $g$ equals $1$ iff good~$g$ is in the bundle).

\paragraph{G\"olz Section~2 base~\protect\cite{Golz2026} ($3 \times 9$, Lean~4 formalised).}

Row sums are $(545, 494, 516)$, all $< 1024$ (permitting sound $10$-bit integer kernel arithmetic in Lean~4):
\[
\begin{pmatrix}
143 & 133 & 137 & 22 & 20 & 21 & 29 & 38 & 2 \\
159 & 140 & 133 & 15 &  8 &  1 &  1 & 35 & 2 \\
135 & 133 & 134 & 13 & 11 & 20 & 28 & 40 & 2
\end{pmatrix}.
\]
Across all $3^9 = 19{,}683$ allocations: $0$ PMMS, $515$ EPMMS, $78$ $\EFXzero$, exact optimum $186/187 \approx 0.994652$. Instantiating Theorem~\ref{thm:additive-clone} at $n = 4$ with $H = S_0 + 1 = 546$ and $(c_1, c_2) = (1, 2)$ yields \texttt{pmms\_nonexistence\_all\_n\_plus\_six} at $n = 4$ (verified both in Lean~4 and exhaustively over $4^{10} = 1{,}048{,}576$ allocations: $0$ PMMS).

\paragraph{G\"olz Section~3 base~\protect\cite{Golz2026} ($3 \times 9$, basis for uniform $[1,93]$ lift).}
Row sums are $(92, 156, 221)$, row minima $(1, 2, 2)$, maximum entry $48$:
\[
\begin{pmatrix}
 1 &  3 &  4 &  5 &  8 & 14 & 16 & 18 & 23 \\
10 &  2 & 15 &  6 &  8 & 22 & 31 & 30 & 32 \\
14 &  2 & 22 & 13 & 15 & 27 & 42 & 38 & 48
\end{pmatrix}.
\]
Across $19{,}683$ allocations: $0$ PMMS, $148$ EPMMS, $218$ $\EFXzero$, exact optimum $78/79 \approx 0.987342$. Cloning row~$0$ with $H = 93$ and $c_1 = c_2 = 1$ (in Theorem~\ref{thm:additive-clone}'s row order $\tau = (1,2,0,0)$) gives an alternative $[1,93]$ witness; at $(4,10)$ it has $0$ PMMS, $11{,}322$ EPMMS, and $436$ $\EFXzero$ allocations (explicit EPMMS allocation masks $[192, 256, 63, 512]$ with hypothetical partitions $Y^0 = [192, 23, 808, 0]$, $Y^1 = [192, 256, 562, 13]$, $Y^2 = [512, 256, 63, 192]$, $Y^3 = [0, 0, 511, 512]$).

\paragraph{Compact $(4,10)$ max-$48$ witness ($H = 35$, Proposition~\ref{prop:compact-four-agent}(i)).}
Cloning row~$0$ of G\"olz's Section~3 base with special weight $H = 35$ (displayed below in row order $(0,1,2,0)$ matching its listed witnesses) gives:
\[
\setlength{\arraycolsep}{3.5pt}
\begin{pmatrix}
 1 &  3 &  4 &  5 &  8 & 14 & 16 & 18 & 23 & 35 \\
10 &  2 & 15 &  6 &  8 & 22 & 31 & 30 & 32 &  1 \\
14 &  2 & 22 & 13 & 15 & 27 & 42 & 38 & 48 &  1 \\
 1 &  3 &  4 &  5 &  8 & 14 & 16 & 18 & 23 & 35
\end{pmatrix}.
\]
Across $4^{10} = 1{,}048{,}576$ allocations: $0$ PMMS, $11{,}322$ EPMMS, $840$ $\EFXzero$, exact optimum $78/79$. An explicit EPMMS allocation for the displayed $(0,1,2,0)$ row order is $[63, 192, 256, 512]$ with hypothetical partitions $Y^0 = [63, 512, 256, 192]$, $Y^1 = [808, 192, 23, 0]$, $Y^2 = [562, 192, 256, 13]$, $Y^3 = [384, 112, 15, 512]$. Moreover, in the alternative $[1,93]$ clone, raising one distinct special entry from $93$ to $94$ for each clone $i \ge 3$ preserves nonexistence while achieving full rank~$n$ (joint linear independence, via $\det = -48 \ne 0$ on columns $0,1,2$ of G\"olz~\S3) with weights in $\{1,\dots,94\}$ at $m = n + 6$ (at $(4,10)$: $0$ PMMS, full rank~$4$, exact optimum $78/79$, verified by the supplementary exact-arithmetic script, alongside a $W = 2$ pairwise nonproportional perturbation of the max-$48$ matrix with max weight~$96$ and optimum $78/79$).

\paragraph{Four-distinct-row $(4,10)$ max-$200$ witness (Proposition~\ref{prop:compact-four-agent}(ii)).}
All four rows are pairwise distinct and strictly positive:
\[
\setlength{\arraycolsep}{2.4pt}
\begin{pmatrix}
143 & 133 & 137 & 22 & 20 & 21 & 29 & 41 & 2 & 141 \\
159 & 140 & 133 & 15 &  8 &  1 &  1 & 35 & 2 & 156 \\
135 & 133 & 134 & 13 & 11 & 18 & 28 & 40 & 3 & 185 \\
139 & 136 & 137 & 20 & 18 & 23 & 29 & 48 & 2 & 200
\end{pmatrix}.
\]
Across $4^{10} = 1{,}048{,}576$ allocations: $0$ PMMS, $7{,}332$ EPMMS, $168$ $\EFXzero$, exact optimum $190/191 \approx 0.994764$. Explicit EPMMS allocation $[281, 130, 100, 512]$ with hypothetical partitions $Y^0 = [281, 640, 100, 2]$, $Y^1 = [880, 130, 12, 1]$, $Y^2 = [512, 386, 100, 25]$, $Y^3 = [504, 6, 1, 512]$.

\subsection{Sharpness Boundary Checks for $H$ and Padding Scale $W$}
\label{app:additive-boundary}

Independent exact verification confirms two tightness boundaries:
\begin{enumerate}
\item \textbf{$H = 34$ cliff.} Lowering the special weight from $H = 35$ to $H = 34$ in the compact max-$48$ clone restores exact PMMS both at $(4,10)$ (witness masks $[513, 260, 96, 154]$) and at $(5,11)$ (witness masks $[1025, 260, 96, 512, 154]$).
\item \textbf{$W = 1$ vs.\ $W = 2$ padding.} Appending one unit good ($r = 1$) without scaling ($W = 1$) restores exact PMMS on both G\"olz Section~2 (witness masks $[850, 41, 132]$) and G\"olz Section~3 (witness masks $[784, 161, 78]$). Scaling by $W = r + 1 = 2$ yields $0$ PMMS allocations across all $3^{10} = 59{,}049$ allocations for both matrices, matching Proposition~\ref{prop:additive-padding}.
\end{enumerate}

\paragraph{Exact-only lift at $H=92$.}
For the Section~3 matrix with row~$0$ cloned, append weights
$(92,1,1,92)$ in row order $(0,1,2,0)$. The row-$0$ total on old
goods is $92$, so Theorem~\ref{thm:additive-clone} proves
nonexistence. Exact enumeration of the $4^{10}$ allocations gives
$\rho=78/79$ with four labelled maximisers at this size.

\begin{table*}[t]
\centering
\small
\setlength{\tabcolsep}{3.5pt}
\begin{tabularx}{\textwidth}{@{}>{\raggedright\arraybackslash}p{.215\textwidth}ccrl>{\raggedright\arraybackslash}p{.155\textwidth}>{\raggedright\arraybackslash}X@{}}
\toprule
Instance & \((n,m)\) & \shortstack{Distinct\\rows} & Max weight & Optimum \(\rho(v)\) & Cut or bound & Verification tier \\
\midrule
\citeauthor{Golz2026}~\shortcite{Golz2026}, \S2 & \((3,9)\) & 3 & 159 & \(186/187\) & All fail & T1 nonexistence, T4 ratio/cuts \\
\citeauthor{Golz2026}~\shortcite{Golz2026}, \S3 & \((3,9)\) & 3 & 48 & \(78/79\) & Row 1 passes & T4 \\
\citeauthor{Malek2026}~\shortcite{Malek2026}, headline & \((3,9)\) & 3 & 763 & \(1223/1239\) & Rows 0, 1 pass & T4 \\
\citeauthor{Malek2026}~\shortcite{Malek2026}, LP archive & \((3,9)\) & 3 & \(0.249136^{\dagger}\) & \(\approx0.987019^{\dagger}\) & Rows 0, 1 pass & T4 \\
\texttt{strongMatrix} & \((3,9)\) & 3 & \(10\,002\,183\) & \(5340614/5410783\) & Row 1 passes & T1 ratio/clone (Cor.~\ref{cor:approx-instantiations}), T4 cuts \\
Compact max-97 & \((3,9)\) & 3 & 97 & \(155/157\) & All fail & T4 \\
\addlinespace
Compact max-48 & \((4,10)\) & 3 & 48 & \(78/79\) & N/A & T4 \\
Four distinct rows & \((4,10)\) & 4 & 200 & \(190/191\) & N/A & T4 \\
\addlinespace
Cut example, base & \((3,9)\) & 3 & \(4\,800\) & \(3200/3201\) & Row 0 fails; 1, 2 pass & T4 \\
Cut example, clone (Prop.~\ref{prop:cut-necessity}) & \((4,10)\) & 3 & \(18\,202\) & \(3400/3401\) & N/A & T4 \\
\citeauthor{Wang2026PolynomialEPMMS}~\shortcite[Table~2]{Wang2026PolynomialEPMMS} & $(3,9)$ & 3 & $264\,359$ & $87151/88293$ & All fail & T4 \\
\cite[Thm.~5.2]{FeldmanNissan2026} & $(6,25)$ & 2 & 1 & $(\sqrt{79}-5)/4$ & Fails: $c_i^{(6)}=c_6$ & Exact Python + type-count replay \\
Exact-only $H=92$ lift & $(4,10)$ & 3 & 92 & $78/79$ & N/A & T4 \\
$B_5$ & $(3,9)$ & 3 & 318 & $351/352$ & Row 1: $490/491$ (at target) & Exact Python \\
$B_6$ & $(3,9)$ & 3 & 318 & $325/326$ & Row 1: $490/491$ (at target) & Exact Python \\
Direct strict rankings & $(4,10)$ & 4 & $2\,000$ & $351/352$ & Uniform bound $490/491$ & Exact Python + Lean local inequalities \\
\bottomrule
\end{tabularx}
\par\smallskip
\raggedright
N/A = inapplicable. T1 = Lean~4 kernel. T4 = exact Python~3 replay. Fails means the cut fails at the base optimum. Nine-good base cuts are $c_i^{(3)}$, tested at the optimum unless a target is shown. The target for $B_5,B_6$ is $490/491$. \(\dagger\) Unscaled decimal input has max weight shown to six decimals. The exact $10^{18}$-scaled maximum is \(249135999290016950\). Exact optimum is
\(73418961428898171/74384579640240188\).
\caption{Additive witness archive with zero-based row indices; row cuts $c_i^{(n_0)}$ apply to the listed $(n_0,m_0)$ bases, and decimals are rounded. Only the marked Lean row carries a Lean-certified approximation ratio; all other optima, including Wang's distinct-strict $(3,9)$ matrix and Feldman and Nissan's $(6,25)$ base (not a distinct-strict profile), are verified by exact Python~3 arithmetic and type-count replay.}
\label{tab:additive-witnesses}
\end{table*}

\subsection{Direct strict-ranking construction}\label{app:strict-rankings}
\begin{proof}[Proof of Theorem~\ref{thm:strict-rankings}]
\textbf{Exact bases.}
Number old goods and base rows from zero. Starting with the matrix $G$ in
\citeauthor{Golz2026}~\shortcite[\S2]{Golz2026}, put $B_t=2G+E_{1,t}$,
where $E_{1,t}$ has its only unit entry at row $1$, column $t$. Explicitly,
for $t=5,6$ these are
\[
\setlength{\arraycolsep}{2pt}
B_t=\begin{pmatrix}
286&266&274&44&40&42&58&76&4\\
318&280&266&30&16&2+\mathbf1_{t=5}&2+\mathbf1_{t=6}&70&4\\
270&266&268&26&22&40&56&80&4
\end{pmatrix}.
\]
The exact optima of $G,B_5,B_6$ are $186/187,351/352,325/326$, respectively.
Here is the finite calculation used by \texttt{verify\_all.py}. For each
row $i$ and mask $P$, form $s_i(P)$ by summing its weights. Compute
$b_i(P)=\max_{T\subseteq P}\min(s_i(T),s_i(P\setminus T))$.
For each of the $3^9$ owner maps, form its three masks and take the least
of the six clipped ratios $s_i(A_i)/b_i(A_i\cup A_j)$, giving a zero
benchmark score one. Compare ratios by exact cross multiplication.
The unique maximising mask tuples for $B_5,B_6$ are $(84,41,386)$ and
$(58,321,132)$, with bit $g$ representing good $g$. Every positive
benchmark in either perturbed base is at least $2$, since both sides
of a positive split contain a good. The sorted clone weights are
$(2,3,4,16,30,70,266,280,318)$ with sum $989$. Both clone cuts equal
$1-2/(989-3-4)=490/491$, above both optima.

\textbf{Profile.}
Take the scale $L$ from the theorem, so $k,r<L$ and $1001\Sigma_r<L$.
Scale the first and third rows of $B_5$ by $L$ for the two non-clones.
Use $k+1$ clones $R_0,\dots,R_k$ with the scaled middle row of $B_5$,
except that $R_k$ uses $B_6$ for $k>0$. Add $k$ specials $d_j$ indexed
by $0\le j<k$. The non-clones value $d_j$ at $L+j$ and clone $R_\ell$
values it at $1000L+((j-\ell)\bmod k)$, with residues in
$\{0,\dots,k-1\}$. For $k=0$ there are no specials. Add $r$ padding
goods with weights $1,\dots,r$ in each row.

\textbf{Padding-only bundles and special isolation.}
Suppose a complete allocation has score $\alpha>C(L,r)\ge490/491$.
A viewer with a padding-only bundle, including an empty one, has
utility at most $\Sigma_r$. One rival holds at least two of the
$n+6$ old or special goods distributed across $n-1$ rivals.
Separating those two goods guarantees a share at least $L$, so
the viewer's score is at most $\Sigma_r/L<1/1000$.
Thus every bundle contains an old good or special.

For $k>0$, some clone $i^*$ has no special. Its utility $u$ is at
most $989L+\Sigma_r$ in its row $w$. If a rival holds two specials,
separate them to get share at least $1000L$. The resulting ratio
is at most $(989+1/1001)/1000<490/491$.
If a rival holds a special $d$ and an old good $x$, the $k+1$
outside bundles contain at most $k-1$ specials. Choose old goods
$y,z$ in two different bundles outside the comparison pair, neither
containing a special. This count
also covers $k=1,2$. Write $T=989L-w(y)-w(z)$. Disjointness gives
$u+w(x)\le T+\Sigma_r$. For either clone row, if $w(x)=2L$ then
$w(y)+w(z)\ge7L$ and $T\le982L=491w(x)$. Otherwise
$T\le989L<491(3L)\le491w(x)$.
The split into $\{d\}$ and its complement has share at least $u+w(x)$,
because $w(d)\ge1000L>989L+\Sigma_r$ and the complement contains the
viewer bundle and $x$. Thus the ratio is at most
\[
\frac{u}{u+w(x)}\le 1-\frac{1}{491+\Sigma_r/(2L)}=C(L,r).
\]
This contradicts the score assumption. There are exactly $k$ special
holders with no old goods, possibly holding padding. The other three
agents hold all nine old goods. At $k=0$ this conclusion is immediate.

\textbf{Non-clone exclusion and base reduction.}
If a non-clone holds a special, a rival with at least three old goods
permits a split with an old good on each side, guaranteeing share
at least $4L$. The non-clone's own utility is at most
$L+k-1+\Sigma_r<2L+L/1001$, giving ratio below $490/491$.
The three agents without specials therefore comprise both non-clones
and a clone. Restricted to the old goods, their profile is $LB_5$
or $LB_6$. A base comparison with share $b\ge2$ has own utility
at most $(351/352)b$. Extending its split by distributing the new
goods preserves share at least $Lb$. Its padded ratio is at most
$351/352+\Sigma_r/(2L)<490/491$ because
$490/491-351/352=139/(491\cdot352)>1/2002$.
This final contradiction establishes $\rho(v)\le C(L,r)$.
Since $\Sigma_r/(2L)<1/2002$, the bound is strictly below
$980981/982983<491/492<499/500$, and $C(L,0)=490/491$.

\textbf{Order and rank.}
All weights are positive integers. Padding is below the other blocks.
In a non-clone row the specials are below $2L$ and the old weights are
at least $4L$. In a clone row the old weights are at most $318L$ and
the specials are at least $1000L$. Each block is internally strict,
since the unit perturbation breaks the sole old tie. The non-clones
disagree on goods $3,5$ and each disagrees with the clones on $1,2$.
For $k>0$, the first $k$ clones have different best specials
$d_{(\ell-1)\bmod k}$, and the last clone reverses goods $5,6$.
When $k=1$ the reversal alone separates the clones, and when $k=0$
there is only one clone.

The two non-clones and $R_0$, taken in base row order, have minor
$15309(2L)^3$ on columns $0,1,2$. For $k>0$, adjoin $R_k-R_0$ and
$R_\ell-R_{\ell-1}$ for $1\le\ell<k$. These span the full row space.
In a dependence the minor eliminates the representative coefficients.
Then columns $5,6$ eliminate $R_k-R_0$, supported only there with
entries $(-L,L)$. The consecutive differences on specials are
$k\mathbf e_{\ell-1}-\mathbf1$. The last special coordinate forces
their coefficients to sum to zero, and each remaining coordinate
forces one coefficient to vanish. For $k=1$ there are no consecutive
differences. For $k=0$ the minor suffices. Hence rank is $n$.

\textbf{Weights and replay.}
The maximum is $318L$ for $k=0$ and $1000L+k-1$ otherwise, giving
$O(m+r^2)$. At $r=0$, $L=k+1$ and $m$ distinct positive integers
require a maximum at least $m$. Exact replays of the constructed
$(3,9),(3,10),(4,10)$ cases give optima $351/352,351703/352705,351/352$.
The structural replay checks all $90$ profiles with $3\le n\le12$
and $0\le r\le8$.
\end{proof}

\paragraph{Bounds by continuity.}
At fixed size the score is continuous on positive profiles, since
pools of at most one good have neutral scores and larger pools have
positive continuous benchmarks. Distinct compatible strict refinements
give open order cells arbitrarily near the profile. Full rank is dense
in each cell since a fixed $n$-column minor is a nonzero polynomial.
Choose nearby rational rows of full rank in the cells and clear a
common denominator. G\"olz's \S2 lift has $2k!$ orders per clone
from its tie and its equal specials, enough for $k+1$ clones.
Theorems~\ref{thm:approx-clone}--\ref{thm:approx-padding} thus imply
strict-ranking full-rank scores below $490/491+\varepsilon$ for every
$\varepsilon>0$ throughout the same size range. The tie-free $78/79$,
$q_{\mathrm L}$ and $q_{\mathrm{Malek}}$ lifts have $k!$ refinements
per clone at surplus six and $k!r!$ after unit padding. This yields
their infimum bounds for $n=3$ or $n\ge6$, and for $n=4,5$ if $r\ge2$.
For Feldman--Nissan, each old type has $(5!)^2 15!$ orders and the
cloned type gains a factor $(n-6)!$, enough for distinct refinements
of all rows. The strict full-rank infimum is therefore at most $c_6$
for $n\ge6,m\ge n+19$, and at most $q_{\mathrm{FN}}$ for $n=6,m\ge25$ by starting from the base itself.
These continuity bounds allow arbitrary positive slack and supply
no weight estimate. Theorem~\ref{thm:strict-rankings} supplies an explicit
polynomial-weight profile and a certified endpoint at surplus six.

\paragraph{Round-robin weight lower bound.}
For strictly positive integer additive values with strict rankings and maximum entry $W$, round robin is EF1: each pick of $i$ dominates the following pick of $j$, allowing for one initial pick of $j$ worth at most $W$. Thus $v_i(A_j)\le u_i+W$ for $j\ne i$, where $u_i=v_i(A_i)$, and $nu_i\ge v_i(M)-(n-1)W\ge m(m+1)/2-(n-1)W$. Let $U$ be the last expression divided by $n$.
Additivity gives $\mu_i^2(A_i\cup A_j)\le u_i+W/2$, so if $U>0$ then $\rho(v)\ge 2U/(2U+W)$.
For $0<q<1$, a barrier $\rho(v)\le q$ therefore forces
\[
W\ge\frac{(1-q)m(m+1)}{qn+2(1-q)(n-1)}=\Omega_q(m^2/n),
\]
which also holds directly if $U\le0$. This rules out $O(m)$ weights when $m/n\to\infty$ and matches Theorem~\ref{thm:strict-rankings}'s $O(m+r^2)=O(m^2)$ growth for fixed $n$.

\subsection{Positive integer padding}\label{app:additive-padding-proof}
\begin{proof}
Restricting any allocation $\calA$ to $[m_0]$ gives $(i,j)$ and $T \subseteq A^0_i \cup A^0_j$ with integer $u := v_i(A^0_i)$ and $L := \min\{v_i(T), v_i((A^0_i \cup A^0_j)\setminus T)\} \ge u + 1$; extending $(T, (A^0_i \cup A^0_j)\setminus T)$ by distributing padding goods in $A_i \cup A_j$ arbitrarily gives both sides $\ge (r+1)L > (r+1)u + r \ge v'_i(A_i)$, violating PMMS.
\end{proof}

\section{Supplementary Details for Section~\ref{sec:approx} (Approximation Barriers and Parametric Proofs)}
\label{app:approx}

Appendix~C records row choices, scale conditions and a finite-scale padding jump, together with exact Malek/Wang/Feldman and Nissan replays, a guard threshold $\theta$ and a surplus-19 lift $c_6$. Failed Wang cuts do not amount to an impossibility claim; rational approximation and target-dependent padding bound the positive-integer infimum from above, leaving its exact value open.

\subsection{Cut-Necessity Counterexample and Compact Max-$97$ Matrix}
\label{app:cut-counterexample}

\paragraph{Synthetic cut-necessity witness (Proposition~\ref{prop:cut-necessity}).}
Multiplying the entries of \citeauthor{Golz2026}'s~\shortcite[\S3]{Golz2026} matrix by 100 and resetting $w_{0,0} := 1$ produces the $(3,9)$ profile $v_{\mathrm{cut}}$:
\[
\setlength{\arraycolsep}{2.2pt}
\begin{pmatrix}
   1 & 300 &  400 &  500 &  800 & 1400 & 1600 & 1800 & 2300 \\
1000 & 200 & 1500 &  600 &  800 & 2200 & 3100 & 3000 & 3200 \\
1400 & 200 & 2200 & 1300 & 1500 & 2700 & 4200 & 3800 & 4800
\end{pmatrix}.
\]
Row~$0$ has sum $S_0 = 9{,}101$, three smallest entries $1 \le 300 \le 400$, and cut threshold $c_0^{(3)}(w_0,O) = 1 - 1/(9101 - 300 - 400) = 8400/8401 \approx 0.999881$ (rows~$1$ and~$2$ pass with $c_1^{(3)} = 70/71$ and $c_2^{(3)} = 96/97$). Exhaustive rational enumeration over $3^9$ allocations gives $\rho(v_{\mathrm{cut}}) = 3200/3201 \approx 0.999688 < 8400/8401$. Forming $\mathsf{Clone}_4(v_{\mathrm{cut}}; 0, 18202, (1,1))$ (in Theorem~\ref{thm:approx-clone}'s row order $\tau = (1,2,0,0)$) and enumerating all $4^{10}$ allocations gives exact optimum $3400/3401 \approx 0.999706 > 3200/3201$, attained at bundle masks $[260, 96, 513, 154]$ (where clone agent~$2$ holds the mixed bundle $\{0, 9\}$ of value $1 + 18{,}202 = 18{,}203$; verified EPMMS partitions $Y^0 = [260, 59, 192, 512]$, $Y^1 = [543, 96, 128, 256]$, $Y^2 = [510, 0, 513, 0]$, $Y^3 = [101, 256, 512, 154]$).

\paragraph{Compact max-$97$ all-row test failure (Proposition~\ref{prop:cut-necessity}).}
The strictly positive $(3,9)$ integer profile
\[
\begin{pmatrix}
 1 & 3 &  4 &  5 &  8 & 14 & 16 & 18 & 23 \\
29 & 5 & 44 & 18 & 23 & 64 & 91 & 88 & 94 \\
28 & 4 & 44 & 26 & 30 & 54 & 85 & 77 & 97
\end{pmatrix}
\]
has exact optimum $155/157 \approx 0.987261 < 78/79$ (attained by $5$ allocations), while all three row cut thresholds exceed $155/157$: $c_0^{(3)} = 84/85 \approx 0.988235$, $c_1^{(3)} = 82/83 \approx 0.987952$, and $c_2^{(3)} = 387/391 \approx 0.989770$. Nevertheless, exhaustive $4^{10}$-allocation checks of the $(4,10)$ clones with $H = 2S_t$ for $t \in \{0,1,2\}$ ($H = 184, 912, 890$) show that all three clones preserve the exact optimum $155/157$.

\subsection{Complete Parametric Verification of Proposition~\ref{prop:finite-scale-jump}}
\label{app:finite-scale}
For $W=1$ the allocation with bundle masks $(266,192,565)$
satisfies exact PMMS by direct subset enumeration.

Recall $v_{\mathrm{G3}}^{(W)}$ scales $v_{\mathrm{G3}}$ by $W \in \mathbb Z_{\ge 1}$ and appends good $g = 9$ with weight~$1$ for every agent. Write the value of any bundle $S \subseteq [10]$ to agent~$i$ as $u W + f$, where $u = v_{\mathrm{G3}, i}(S \cap [9]) \in \mathbb Z_{\ge 0}$ and $f = \mathbf{1}_{9 \in S} \in \{0,1\}$.

\begin{lemma}
\label{lem:lex-W}
For every integer $W \ge 2$ and all pairs $(u_1, f_1), (u_2, f_2) \in \mathbb Z_{\ge 0} \times \{0,1\}$, we have $u_1 W + f_1 \le u_2 W + f_2$ if and only if $(u_1, f_1) \le_{\mathrm{lex}} (u_2, f_2)$ (i.e., $u_1 < u_2$, or $u_1 = u_2$ and $f_1 \le f_2$).
\end{lemma}

\begin{proof}
If $u_1 < u_2$, then $u_2 - u_1 \ge 1$ and $f_1 - f_2 \le 1 < 2 \le W$, so $u_1 W + f_1 < u_2 W + f_2$. If $u_1 = u_2$, then $u_1 W + f_1 \le u_2 W + f_2 \iff f_1 \le f_2$.
\end{proof}

The proof of Lemma~\ref{lem:lex-W} extends directly to every real $W \ge 2$. For allocation $\mathcal A$ of $[10]$ and ordered pair $(i, j)$, the $2$-way maximin split of $A_i \cup A_j$ under $v_{\mathrm{G3}}^{(W)}$ can be fixed across $W \ge 2$, with $(b, e) \in \mathbb Z_{\ge 0} \times \{0,1\}$ and $\mu_i^2(A_i \cup A_j) = b W + e$. Every ordered pair in the attaining allocation has a positive benchmark. For $(b, e) \ne (0,0)$, clearing positive denominators gives

\[
\frac{u W + f}{b W + e} \;\le\; \frac{78W + 1}{79W} \iff F(W) \;\ge\; 0,
\]
where $F(W) := (78b - 79u)W^2 + (b + 78e - 79f)W + e$. Writing $F(W) = F(2) + F'(2)(W - 2) + (78b - 79u)(W - 2)^2$, the three inequalities $F(2) \ge 0$, $F'(2) \ge 0$, and $78b - 79u \ge 0$ are sufficient to certify $F(W) \ge 0$ for \emph{every} real $W \ge 2$.

Exact finite enumeration over all $3^{10} = 59{,}049$ owner maps (reproducible via \texttt{verify\_all.py}) confirms:
\begin{enumerate}
\item For every one of the $59{,}049$ allocations, there exists an ordered pair $(i, j)$ with $(b, e) \ne (0,0)$ satisfying $F(2) \ge 0$, $F'(2) \ge 0$, and $78b - 79u \ge 0$. Hence $\rho(v_{\mathrm{G3}}^{(W)}) \le (78W + 1)/(79W)$ for all $W \ge 2$.
\item For the allocation with bundle masks $(266, 192, 565)$ (i.e., $A_0 = \{1,3,8\}$, $A_1 = \{6,7\}$, $A_2 = \{0,2,4,5,9\}$), every ordered pair $(i, j)$ satisfies $-F(2) \ge 0$, $-F'(2) \ge 0$, and $79u - 78b \ge 0$, certifying $(uW + f)/(bW + e) \ge (78W + 1)/(79W)$ for all $W \ge 2$; on pair $(2, 1)$ we have $(u, f, b, e) = (78, 1, 79, 0)$, attaining exact equality.
\end{enumerate}
Specialising to $W = 10, 50, 100$ recovers the exact checks $781/790$, $3901/3950$, and $7801/7900$.

\subsection{Explicit Matrices for \texttt{strongMatrix} and \protect\citeauthor{Malek2026}~\protect\shortcite{Malek2026} Benchmarks}
\label{app:strong-malek}

\paragraph{Pure Lean~4 certified base \texttt{strongMatrix} (Corollary~\ref{cor:approx-instantiations}(i)).}
The three integer rows (maximum entry $10{,}002{,}183$) are:
\begin{align*}
v_0 &= (434038,\, 1304126,\, 1736979,\, 2174010,\, 3478574,\\
    &\phantom{=(} 6088093,\, 6956075,\, 7826285,\, 10002183),\\
v_1 &= (1560882,\, 310672,\, 2341780,\, 936867,\, 1249049,\\
    &\phantom{=(} 3437107,\, 4843376,\, 4687617,\, 4999176),\\
v_2 &= (2909020,\, 421023,\, 4574283,\, 2698513,\, 3119538,\\
    &\phantom{=(} 5621923,\, 8749046,\, 7912458,\, 9993276).
\end{align*}
Row~$1$ has sum $S_1 = 24{,}366{,}526$, three smallest entries $310{,}672 \le 936{,}867 \le 1{,}249{,}049$, and cut threshold $10934969/11090305 \approx 0.985994 < 5340614/5410783$. Its exact optimum is attained by the owner map $(0,0,2,2,0,1,2,1,0)$ (bundle masks $(275, 160, 76)$). Swapping rows $0$ and $1$ gives the Lean~4 cloned base (formal declaration mapped in the supplementary material), whose $H = 2S_1 = 48{,}733{,}052$ clone attains exact optimum $5340614/5410783$ for all $(n, n+6)$ ($n \ge 3$).

\paragraph{\protect\citeauthor{Malek2026}~\protect\shortcite{Malek2026} benchmarks (Corollary~\ref{cor:approx-instantiations}(ii)).}
The LP input is \url{search/lp_optimum_from_golz_78_79.json} from \url{pmms-approximation-barrier-reproducibility.zip} (Zenodo DOI \url{10.5281/zenodo.24774473}). The archived file is byte-identical to the input at pinned GitHub commit \texttt{e7b3bd263acf7ecad3b28\allowbreak ba5b0c66428a845986d}, SHA-256 \texttt{9df6e0a9deb5afb5f7c311dc1b98d218a\allowbreak ea13b3d2c4c286a9900d3e5aec64045}. All 27 entries match the $10^{18}$-scaled replay in the supplementary verifier.

Malek's deposit PDF headline integer profile (maximum weight $763$, exact optimum $1223/1239 \approx 0.987086$) has row cut thresholds $c_0^{(3)} = 95/97 \approx 0.979381$ (pass), $c_1^{(3)} = 141/143 \approx 0.986014$ (pass), and $c_2^{(3)} = 3051/3083 \approx 0.989620$ (fail). Malek's archived LP profile (exact $10^{18}$-scaled integers provided in the supplementary code package, approximate unit row sums up to $\sim 10^{-16}$ LP rounding) has unique attaining bundle masks $(272, 135, 104)$, exact optimum $73418961428898171/74384579640240188 \approx 0.98701857$, and row cut thresholds:
\begin{align*}
c_0^{(3)} &= \frac{90368497990562197}{92960832683237965} \approx 0.972114 \quad (\text{pass}),\\
c_1^{(3)} &= \frac{179572026096199492}{182524381521503843} \approx 0.983825 \quad (\text{pass}),\\
c_2^{(3)} &= \frac{434460473467363355}{439041481696091776} \approx 0.989566 \quad (\text{fail}).
\end{align*}

\subsection{Instantiating the lift}\label{app:lift-instantiations}
For the Section~3 base of \cite{Golz2026}, clone original row~$1$,
whose cut is $70/71\le78/79$. For the Lean-certified instance,
the optimum is $q_{\mathrm L}=5340614/5410783$ and original row~$1$
has cut $10934969/11090305\le q_{\mathrm L}$. For the archived LP
profile of \cite{Malek2026}, use original row~$0$ with cut
$90368497990562197/92960832683237965\le
q_{\mathrm{Malek}}=73418961428898171/74384579640240188$.
The exact replay of that archive uses positive integer entries. See Appendix~\ref{app:strong-malek} for the two archived matrices and certificates.
Relabel the selected row as $0$. For each of the three positive
integer bases at optimum $q$, scale old weights by
$\lceil1/q\rceil$, use $c_t=1$, and take
$H=\lceil S_0/q\rceil$ for the scaled total. Scaling preserves
the cut and optimum and ensures $q b_t\ge1$.
Theorem~\ref{thm:approx-clone} retains $q$; then
Theorem~\ref{thm:approx-padding} gives the infimum bound above surplus six.

In the base of \cite[Theorem~5.2]{FeldmanNissan2026}, let
$q_{\mathrm{FN}}=(\sqrt{79}-5)/4$. Each row has five copies
of $a=4q_{\mathrm{FN}}-3$, five of $b=16(1-q_{\mathrm{FN}})$,
and fifteen ones, with $0<b<a<1$. In the common column order
$(A^5,B^5,C^{15})$, the first three rows are $(a^5,b^5,1^{15})$
and the last three are $(b^5,a^5,1^{15})$, where superscripts
indicate repetitions. The six smallest entries
are five copies of $b$ and one of $a$, so the cut denominator
is $S-4b-a=4a+b+15=19$ and the cut is $c_i^{(6)}=1-b/19=c_6$ in
either type. As $c_6-q_{\mathrm{FN}}=3(1-q_{\mathrm{FN}})/19>0$,
take $\theta=c_6$, $H=23$, and $c_t=1/4$. Here $S=80-60q_{\mathrm{FN}}$,
$\theta H>S$, and $\theta b>1/4$. Projection gives the real bound.

For fixed size the score is continuous on positive additive profiles.
Every pool of size at least two has a positive benchmark, continuous
as a finite maximum of minima, and smaller pools have constant
neutral score. Capping, finite minima and the maximum over all
allocations preserve continuity. For each $\alpha\in(c_6,1]$,
approximate the real lift by a positive rational profile whose score
is below $\alpha$, and clear denominators. For larger $m$ choose
the rational profile with score below an intermediate
$\beta\in(c_6,\alpha)$ before applying positive approximate padding.
This proves the claimed upper bound on the integer infimum.

\subsection{Approximate padding proof}\label{app:approx-padding-proof}
\begin{proof}
Choose $\theta<\beta<\alpha$ and $W>r/(\alpha-\beta)$.
Restrict any allocation to the old goods. It fails $\beta$-PMMS, so
some split has integer minimum $b\ge1$ and own value $u<\beta b$.
Extending the split by its pool's padding keeps both sides at least
$Wb$, and the new own utility is at most $Wu+r<\alpha Wb$.
\end{proof}

\subsection{Wang's nine-good witness}\label{app:wang-cuts}
The unrestricted positive integer profile in Table~2 of
\citeauthor{Wang2026PolynomialEPMMS}~\shortcite{Wang2026PolynomialEPMMS}
has exact optimum $87151/88293$. In source row order the first five
columns and last four columns are
\[
\setlength{\arraycolsep}{2pt}
\begin{gathered}
\begin{pmatrix}
4703&39948&16687&48865&89337\\
58827&9195&99687&40617&49755\\
63340&9132&99455&58774&67906
\end{pmatrix},
\\
\begin{pmatrix}
171359&177245&187496&264359\\
144753&199135&194389&203642\\
122166&190130&171985&217114
\end{pmatrix}.
\end{gathered}
\]
Every row has a distinct strict ranking. Exact enumeration of the
$3^9$ allocations finds one labelled maximiser. The three row
cuts are $938661/943364$, $900433/909628$ and $217189/219472$,
all strictly above $87151/88293$.

\bibliographystyle{named}
\bibliography{references}
\end{document}